\pdfoutput=1

\documentclass{aa}  
\usepackage{xcolor}
\usepackage[varg]{txfonts}
\usepackage[colorlinks=true, allcolors=blue, urlcolor=blue, citecolor=blue, linkcolor=blue]{hyperref}
\usepackage{graphicx}

\newcommand{\sn}{\ensuremath{\mathrm{S/N}}\xspace}
\newcommand{\snreal}{\ensuremath{\mathrm{S/N}_{\rm real}}\xspace}

\begin{document}

\title{Recovering complex non-parametric line-of-sight velocity distributions with \textsc{Bayes-LOSVD}:\\ The FCC 47 nuclear star cluster}
\titlerunning{Recovering complex non-parametric LOSVDs with Bayes-LOSVD}
\authorrunning{Lamprecht et al.}

   \author{J. Lamprecht
   \inst{1,2}
   \and
   J. Falc\'on-Barroso
      \inst{3,4}
      \and
      T. Jerabkova\inst{1}
      \and
      P. Jethwa\inst{2}
      \and
      K. Fahrion\inst{2}
      \and
      M. Lyubenova\inst{5}
      \and
      M. Martig\inst{6}
   }

\institute{Department of Theoretical Physics and Astrophysics, Masaryk University, Kotl\'a\v{r}sk\'a 267/2, 611 37 Brno, Czech Republic \\
\email{lamprecht@sci.muni.cz}
\and
Department of Astrophysics, University of Vienna, T\"urkenschanzstra{\ss}e 17, 1180 Vienna, Austria
\and
Instituto de Astrof\'{\i}sica de Canarias, V\'{\i}a L\'actea s/n, E-38205 La Laguna, Tenerife, Spain
\and
Departamento de Astrof\'{\i}sica, Universidad de La Laguna, E-38200 La Laguna, Tenerife, Spain
\and
European Southern Observatory (ESO), Karl-Schwarzschild-Str. 2, 85748 Garching, Germany
\and
Astrophysics Research Institute, Liverpool John Moores University, 146 Brownlow Hill, Liverpool L3 5RF, UK
}

   \date{Received 7 October 2026 / Accepted 1 December 2026}

\abstract
{The full line-of-sight velocity distribution (LOSVD) of stars in galaxies 
contains information about orbital structure beyond that captured by low-order 
kinematic moments. This information can provide valuable constraints for 
dynamical modelling, but non-parametric LOSVD recovery is sensitive to 
observational characteristics and modelling choices.}
{We tested the reliability of non-parametric LOSVD recovery in the nucleus of 
FCC~47 (NGC~1336) and its kinematically decoupled nuclear star cluster (NSC) using a 
new implementation of \textsc{Bayes-LOSVD} in which the LOSVD is regularised 
with a Gaussian-process prior.}
{We analysed optical MUSE and near-infrared SINFONI integral-field spectroscopy 
and compared the recovered LOSVDs with published pPXF kinematics and the original 
\textsc{Bayes-LOSVD} implementation. We repeated the SINFONI analysis after 
degrading the data to MUSE-like spatial and spectral conditions and used a 
forward model to assess the contribution of unresolved rotation and spatial 
mixing.}
{Both datasets reproduce the established nuclear kinematics and recover broad, asymmetric LOSVDs. Matching the SINFONI spatial and spectral conditions to MUSE increases the agreement between the independently recovered profiles; within the NSC effective radius, the SINFONI LOSVDs reproduce the MUSE profile more closely than a Gaussian with the same mean velocity and dispersion does. A Gaussian mixture that preserves the measured local mean velocities and dispersions reproduces much of the aperture-integrated LOSVD, while residual differences, particularly for SINFONI, leave room for additional kinematic complexity. The broad LOSVD morphology is robust across our tests, whereas narrow local features and low-amplitude fluctuations are more sensitive to observational resolution and modelling choices and should therefore be regarded as tentative.}
{The broad non-Gaussian LOSVD morphology in FCC~47 is reproducible across independent datasets, wavelength
regimes, instrumental resolutions, and \textsc{Bayes-LOSVD} implementations. Residual features beyond those explained by spatial mixing,
particularly where independently reproduced, provide the most promising constraints on additional kinematic substructure and targets
for subsequent orbit-based dynamical modelling.}


\maketitle

\section{Introduction}\label{section1}

Stellar kinematics preserve a record of galaxy assembly and evolution by tracing the motions of stars within the gravitational potential. This information is particularly valuable in galactic centres, where accretion, mergers, central mass growth, and angular-momentum redistribution can produce overlapping and dynamically distinct stellar components. Nuclear star clusters (NSCs), among the densest stellar systems in the Universe, are especially informative in this context because their internal kinematics retain signatures of their formation through in situ star formation, star-cluster inspiral, accretion, and mergers \citep{Seth2008, Antonini2015, Guillard2016, Neumayer2020}. Their compact sizes, steep velocity gradients, and coexistence with other nuclear components, however, also make them challenging targets for stellar kinematic extraction \citep{Lyubenova2013, Pinna2021}.

In unresolved stellar systems, the dynamical information is encoded in the line-of-sight velocity distribution (LOSVD). Stellar kinematics are commonly described by the mean velocity ($V$), velocity dispersion ($\sigma$), and higher-order Gauss--Hermite moments $h_3$ and $h_4$ \citep{Bender1990, Gerhard1993,vanderMarel1993}. This compact parametrisation has become the standard language of integrated-light stellar kinematics and is widely used in full-spectrum fitting methods such as the penalised pixel fitting (pPXF) code (\citealt{CappellariEmsellem2004, Cappellari2017}). Although $h_3$ and $h_4$ capture the leading asymmetric and symmetric deviations from a Gaussian, a description by a small number of moments can obscure narrow or multi-peaked structures that may trace dynamically distinct stellar components, such as counter-rotating stellar discs \citep{Rix1992,Pizzella2018}. This information can be particularly valuable for orbit-based dynamical modelling, where the shape of the LOSVD provides constraints on the underlying stellar orbital distribution that are not fully captured by low-order moments \citep[e.g.][]{Reiter2025}. In galaxy nuclei, such constraints can help disentangle orbital structure from the gravitational potential and thereby improve measurements of central mass concentrations, including supermassive black hole (SMBH) masses \citep[e.g.][]{Gebhardt2003, Thomas2004, vandenBosch2008, Krajnovic2009}.

Non-parametric methods instead recover the LOSVD without imposing a predefined functional form (e.g. \citealt{Kuijken1993}). Their flexibility makes them particularly attractive for complex galaxy nuclei, where multiple kinematic components may overlap along the line of sight. At the same time, this flexibility makes the recovered LOSVD sensitive to noise, spectral characteristics, and modelling assumptions. Regularisation and statistically meaningful uncertainty estimates are therefore essential, and complex LOSVD structures must be tested carefully to establish whether they are astrophysical or introduced by the data or analysis method.

\textsc{Bayes-LOSVD} was introduced by \cite{Falcon-Barroso2021} as a Bayesian framework for the non-parametric extraction of LOSVDs from integrated-light spectra. By combining Bayesian inference, regularisation, and principal component analysis (PCA) of a stellar template library, the method was designed to recover complex LOSVD shapes while providing posterior uncertainty estimates. Its scientific potential for studies of galaxy nuclei was demonstrated by \cite{Lamprecht2026}, who applied the implementation presented by \citet{Falcon-Barroso2021} to optical observations obtained with the Multi Unit Spectroscopic Explorer (MUSE) at the Very Large Telescope (VLT) of the Fornax galaxy FCC~47 (NGC~1336). The analysis revealed prominent multi-peaked LOSVDs in the galaxy's unusually large, kinematically decoupled NSC, which rotates about an axis offset by $\sim115\degr$ from that of the main body \citep{Fahrion2019}, suggesting the presence of genuine dynamical substructure.

The complexity of these LOSVDs, however, also motivates an important robustness test. If the recovered structures trace the intrinsic stellar dynamics of FCC~47, they should not depend on a particular software implementation, wavelength regime, or observational dataset. Because the nucleus of FCC~47 is free of dust, optical and near-infrared observations see the same stars without differential extinction, although their absorption features may weight different stellar populations somewhat differently. At the same time, a non-Gaussian LOSVD measured within a finite aperture does not necessarily imply non-Gaussian local velocity distributions, since spatial mixing across a steep velocity gradient can itself produce broad and asymmetric profiles. Establishing the reproducibility of these structures and understanding their origin are therefore prerequisites for using the detailed LOSVD morphology as a constraint in orbit-based dynamical models, where reliable recovery of the full velocity distribution may provide additional leverage on orbital structure and central black hole masses.

A new implementation of \textsc{Bayes-LOSVD} has since become available\footnote{\url{https://github.com/jfalconbarroso/BAYES-LOSVD/tree/experimental}}. It regularises the non-parametric LOSVD using a Gaussian-process (GP) prior while retaining full Bayesian posterior sampling. The degree and characteristic scale of the regularisation are inferred through the GP hyperparameters rather than being fixed a priori, providing a different approach to LOSVD regularisation. The new implementation therefore provides an independent methodological test of whether the complex LOSVD morphology previously identified in FCC~47 is robust to changes in the inference framework.

In this paper, we use FCC~47 as a test case to assess the reproducibility of complex non-parametric LOSVDs across both implementations and independent observational datasets. We first revisit the MUSE/VLT observations with the GP-based implementation of \textsc{Bayes-LOSVD} and test whether the previously reported multi-peaked nuclear LOSVDs are recovered. We then analyse independent near-infrared spectroscopy obtained with the Spectrograph for INtegral Field Observations in the Near Infrared (SINFONI) at the VLT, which probes different spectral features and is subject to different instrumental and template systematics. The published pPXF-based SINFONI kinematics provide an additional benchmark for assessing whether the non-parametric recovery reproduces established low-order kinematic measurements \citep{Cappellari2017, Lyubenova2019}. To isolate the effect of the different observing conditions, we degrade the SINFONI data to MUSE-like spatial and spectral resolution, and we use a simple forward model to assess how much of the aperture-integrated LOSVD shape arises from spatial mixing across the nuclear velocity gradient.

This paper is organised as follows. In Sect.~\ref{section2}, we describe the \textsc{Bayes-LOSVD} methodology and the GP-based implementation used in this work. Sect.~\ref{section3} introduces FCC~47 and the MUSE and SINFONI data. In Sect.~\ref{section4}, we present the recovered LOSVDs and compare their projected kinematics with previous pPXF measurements. We discuss the robustness and limitations of the framework in Sect.~\ref{section5} and summarise our conclusions in Sect.~\ref{section6}.

\section{\textsc{Bayes-LOSVD} upgrades in a nutshell}\label{section2}

\textsc{Bayes-LOSVD} is a Bayesian framework for recovering non-parametric LOSVDs from integrated-light galaxy spectra \citep{Falcon-Barroso2021}. In this work we used a revised implementation of the code. As in the original version, the objective is to infer the full LOSVD rather than a low-order parametric approximation. The principal methodological difference from the original version lies in how the LOSVD is regularised. The simplex prior used by \citet{Lamprecht2026} treats the velocity bins as independent, with a free amplitude, while the smoothing priors of the original code (random-walk and auto-regressive) couple neighbouring bins with a correlation structure fixed by the order chosen by the user. The new implementation instead uses a GP prior whose correlation length is a continuous hyperparameter inferred from the data (Sect.~\ref{sec:gpprior}). In addition, the continuum polynomial is multiplicative rather than additive, and the posterior is sampled with \texttt{NumPyro} instead of \texttt{Stan}. The inference remains fully Bayesian: all model parameters are sampled using Hamiltonian Monte Carlo, yielding posterior distributions for both the LOSVD and the nuisance parameters.

\subsection{Preprocessing and spectral model}

The preprocessing follows \citet{Falcon-Barroso2021}, except that the spatial binning uses \textsc{PowerBin} \citep{Cappellari2025}: spectra and templates are shifted to the rest frame and logarithmically re-binned onto a common grid, each binned spectrum is normalised to unit mean flux, the templates are convolved to the instrumental line-spread function (LSF), and masked pixels are excluded from the fit. The model spectrum is

\begin{equation}
    M(u)=P_m(u)\int\mathcal{L}(v)\,T\!\left(u-\frac{v}{c}\right)\mathrm{d}v,
    \qquad u=\ln\lambda,
\end{equation}
where $T$ is the template spectrum, $\mathcal{L}$ the LOSVD (positive velocities corresponding to redshifts), and $P_m$ a Legendre polynomial accounting for broad-band continuum differences between the data and the templates. The zeroth-order coefficient of $P_m$ is fixed to unity, while the remaining coefficients have $\mathcal{N}(0,0.15)$ priors, so it adjusts the continuum shape but not its normalisation. The LOSVD is represented by amplitudes $l_j$ on $N_v$ velocity bins whose width ($\Delta v$) equals the velocity scale of the re-binned spectra, so the convolution becomes a discrete sum on the pixel grid. To reduce the dimensionality of the inference, the template library can be compressed by a PCA,

\begin{equation}
    T(u)=\bar{T}(u)+\sum_{k=1}^{N_{\mathrm{PC}}} w_k\,T_k(u),
\end{equation}
where the mean template ($\bar{T}$) is normalised to unit mean flux and the principal components ($T_k$) are detrended and scaled to unit standard deviation so that the standard-normal priors on the weights $w_k$ allow variations comparable to the continuum level.

\subsection{Gaussian-process prior}\label{sec:gpprior}

The LOSVD amplitudes are derived from a latent function $\mathbf{f}\sim\mathcal{N}(\mathbf{m},\mathbf{K})$ on the velocity grid, with a constant mean $m_j=1/N_v$, which after the normalisation in Eq.~(\ref{eq:softplus}) corresponds to a flat LOSVD in the absence of information from the data, and a compactly supported Wendland $C^2$ covariance \citep{Wendland1995},

\begin{equation}
    K_{ij}=\sigma_{\rm GP}^{2}\,
    \begin{cases}
    (1-r_{ij})^{4}\,(4r_{ij}+1), & r_{ij}<1,\\[2pt]
    0, & r_{ij}\geq 1,
    \end{cases}
    \qquad
    r_{ij}=\frac{|v_i-v_j|}{\ell_{\rm GP}\,\Delta v}.
\end{equation}

The amplitude $\sigma_{\rm GP}$ sets the size of the variations, and the dimensionless correlation length $\ell_{\rm GP}$, measured in velocity bins, sets the scale over which they occur; bins separated by more than $\ell_{\rm GP}$ bins are uncorrelated. For $\ell_{\rm GP}\leq1$ even adjacent bins become uncorrelated and the regularisation vanishes. We adopted a truncated-normal prior, $\ell_{\rm GP}\sim\mathcal{N}(3.5,0.5)$ on $[1,6]$, which places negligible weight on this un-regularised limit, and $\sigma_{\rm GP}\sim\mathrm{LogNormal}(-2.0,0.7)$. When $\ell_{\rm GP}$ is fixed rather than inferred (Appendix~\ref{appendix:gp}), this prior and its bounds do not apply. The LOSVD follows from $\mathbf{f}$ through the softplus function, $\mathrm{softplus}(x)=\ln(1+e^{x})$,

\begin{equation}
    l_j=\frac{\mathrm{softplus}(f_j)}{\sum_k\mathrm{softplus}(f_k)}, \label{eq:softplus}
\end{equation}
which ensures $l_j\geq0$ and $\sum_j l_j=1$. The kinematic moments are derived afterwards as summary statistics: for each posterior sample, we fitted a Gauss--Hermite expansion \citep{vanderMarel1993, Gerhard1993} to the LOSVD, evaluated at the centres of the velocity bins, and quote the medians and 16th--84th percentile ranges of $V$, $\sigma$, $h_3$, and $h_4$. Here, $h_3$ and $h_4$ follow the normalisation of \citet{vanderMarel1993} used by pPXF and, as coefficients of a truncated expansion, are not identical to the skewness and kurtosis of the LOSVD.

\subsection{Likelihood and sampling}\label{sec:likelihood_posteriorsampling}

After constructing the weighted template spectrum, convolving it with the LOSVD, and applying the multiplicative continuum polynomial, the model spectrum is compared with the observed spectrum over the unmasked pixels using a Gaussian likelihood,

\begin{equation}
    p(\mathbf{y}|\Theta)=\prod_{i\in\mathrm{good}}\mathcal{N}\!\left(y_i\,|\,M_i,\sigma_i^2\right),
\end{equation}
with a wavelength-independent noise level $\sigma_i=1/\min(\mathrm{S/N}_{\rm bin},100)$ for each spatial bin, where $\mathrm{S/N}_{\rm bin}$ is the signal-to-noise ratio estimated during the spatial binning. The cap enforces a minimum noise level of 1\% of the mean flux to account for un-modelled systematics such as calibration, sky subtraction, telluric correction, or template mismatch. The signal-to-noise ratio achieved by the fit, $\snreal=1/\mathrm{std}(y_i-M_i)$, is computed from the residuals of each posterior sample. It is not used in the likelihood, but it is the value quoted wherever an \sn\ is given for a \textsc{Bayes-LOSVD} run. If \snreal\ is lower than the adopted value, the posterior credible intervals are correspondingly underestimated.

The free parameters of each fit are the PC weights $w_k$, the coefficients of the continuum polynomial, whose order $m$ is chosen by the user, the $N_v$ values of the latent function $\mathbf{f}$, and the hyperparameters $\ell_{\rm GP}$ and $\sigma_{\rm GP}$. Each spatial bin is sampled independently with the No-U-Turn Sampler in \texttt{NumPyro} \citep{Phan2019}, using two chains of 500 warm-up and 500 post-warm-up draws and a target acceptance probability of 0.9.

\section{Data and set-up}\label{section3}

FCC~47 (NGC~1336) is a nearby nucleated early-type galaxy in the Fornax cluster and an excellent test case for the present work. Previous optical integral-field studies revealed a kinematically decoupled NSC with complex internal dynamics \citep{Lamprecht2026}. The NSC is remarkably large with an effective radius of $R_{\rm eff}=67\pm11$ pc (\citealt{Turner2012}; $0\farcs75\pm0\farcs13$), making it well resolved by adaptive-optics-assisted SINFONI observations \citep{Eisenhauer2003, Lyubenova2019} and marginally resolved with MUSE \citep{Fahrion2019}. Dynamical modelling further indicates the presence of a SMBH with a mass of $4.4^{+1.2}_{-2.1}\times10^7\,M_\odot$ \citep{Thater2023}.

This combination makes the FCC~47 NSC an ideal test case for \textsc{Bayes-LOSVD}: the NSC is sufficiently nearby and large enough to be well resolved, yet dynamically complex enough that recovering the detailed LOSVD shape is scientifically meaningful rather than merely methodological. FCC~47 therefore provides a natural bridge between methodological validation and physical interpretation. The basic properties of FCC~47 are summarised in Table~\ref{tab:fcc47_properties}.

\begin{table}[!htbp]
    \centering
     \caption{Basic properties of FCC~47 and its NSC. } 
         \label{tab:fcc47_properties}
         \begin{tabular}{p{4cm}p{2.5cm}p{1cm}}
    \hline \hline
    \noalign{\smallskip}
        FCC~47 & & Notes  \\
        \noalign{\smallskip}\hline\noalign{\smallskip}
        \raggedright         Alternative name & NGC~1336 &\\
        Morphological type & S0 & 1\\
        Distance [Mpc] & 18.3 $\pm$ 0.6 & 2\\
        Physical scale [pc arcsec$^{-1}$] & 88.72 & \\
        Effective radius [kpc] & 2.60 & 3 \\
        Stellar mass [$M_{\odot}$] & (1.0 $\pm$ 0.1) $\times 10^{10}$ & 4 \\
        $\sigma_{\rm cen}$ [km s$^{-1}$] & 106 $\pm$ 5 & 5\\
        SMBH mass [$M_{\odot}$] & $4.4^{+1.2}_{-2.1} \times 10^{7} $ & 3 \\
       \noalign{\smallskip} \hline \hline\noalign{\smallskip}
        NSC & & Notes  \\
        \noalign{\smallskip}
        \hline
        \noalign{\smallskip}
        \raggedright Effective radius [pc] &  $67 \pm 11 $ & \\
        Effective radius [$\arcsec$] & $0.75\pm0.13$ & 6\\
        NSC mass [$M_{\odot}$] & $(7.3 \pm 1.2) \times 10^{8} $& 7\\
        \noalign{\smallskip}
        \hline

    \end{tabular}
\tablefoot{(1) \cite{deVaucouleurs1991}. (2)  \cite{Blakeslee2009}. (3) \cite{Thater2023}. (4) \cite{Thater2023} using a dynamical Schwarzschild orbit-superposition model with varying stellar populations and varying IMF. (5) From \cite{Thater2023}, who derived the central velocity dispersion by co-adding the spectra of the MUSE data in elliptical annuli of 1 arcsec. (6) The NSC effective radius is taken from the $g$-band measurement (F475W filter) of \citet{Turner2012}. (7) \cite{Fahrion2019} photometric mass using stellar population models.}
\end{table}

\begin{figure}
    \centering
    \includegraphics[width=0.9\linewidth]{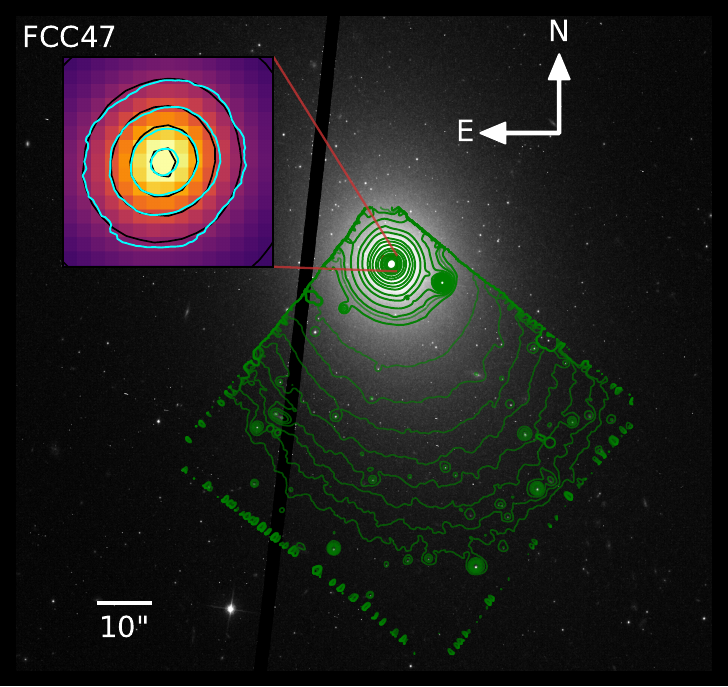}
\caption{Overview of FCC~47. The archival HST/ACS F850LP image
\citep{Jordan2007} is shown in grey scale, with MUSE white-light
isophotes overlaid in green. The inset shows the central
$3\arcsec\times3\arcsec$ of the MUSE white-light image in false colour, with MUSE and SINFONI isophotes shown in black and cyan, respectively. The excellent agreement between the two sets of isophotes demonstrates the alignment of the SINFONI and MUSE data prior to the comparison of their kinematics. North is up and east is to the left.}
    \label{fig:fcc47_image}
\end{figure}

\subsection{MUSE observations and analysis set-up}

We used the MUSE observations of FCC~47 obtained in wide-field mode with the GALACSI adaptive-optics system during Science Verification (Programme 60.A-9192, PI: K.~Fahrion) and presented by \citet{Fahrion2019}. Owing to poor seeing ($\sim1\farcs6$), the adaptive optics achieved a point-spread function (PSF) with a full width half maximum (FWHM) of $\sim0\farcs7$ \citep{Fahrion2019}. The same dataset was analysed with the original implementation of \textsc{Bayes-LOSVD} by \citet{Lamprecht2026}, providing a direct reference for the present work. MUSE \citep{Bacon2010} provides a $1\arcmin\times1\arcmin$ field of view sampled at $0\farcs2$; for the comparison with SINFONI, we restricted the analysis to the central $3\arcsec\times3\arcsec$ after aligning the two datasets using their white-light isophotes (Fig.~\ref{fig:fcc47_image}). We fitted the wavelength range 4750--5450~\AA, sampled at 1.25~\AA\,pixel$^{-1}$, where the instrumental resolution is $\approx2.9$~\AA\ FWHM ($R\approx1770$ at 5100~\AA).

Spatial binning is performed with \textsc{PowerBin} \citep{Cappellari2025}, adopting a target $\sn=100$ and excluding spaxels with $\sn<30$, which results in 218 spatial bins; the \sn\ of each bin is computed from the pipeline variance cube. We verified that using wavelength-dependent uncertainties instead of the constant noise level of Sect.~\ref{sec:likelihood_posteriorsampling} does not noticeably affect the recovered LOSVDs. The stellar continuum is modelled with the MILES single stellar population (SSP) models of \citet{Vazdekis2015}, based on the MILES library \citep{MILES, Falcon-Barroso2011}, BaSTI isochrones, and a revised Kroupa initial mass function (IMF), covering ages of 0.03--14~Gyr and metallicities of $-2.27\leq[\mathrm{M/H}]\leq+0.40$. We prefer MILES to the X-shooter Spectral Library (XSL; \citealt{Verro2022DR3}) used for SINFONI, because MILES SSP models were also used by \citet{Lamprecht2026}, which allows a direct comparison of the two implementations. The library is compressed to nine principal components plus the mean template, which preserve 99.9\% of its variance, and a fifth-order multiplicative Legendre polynomial is included to absorb residual flux-calibration differences between data and templates. We masked the [O\,{\sc iii}]\,$\lambda5007$ emission line over 5005--5015~\AA\ and the outer 2\% of the re-binned spectral range. H$\beta$ shows no emission residuals, while the three times weaker [O\,{\sc iii}]\,$\lambda4959$ line leaves residuals below the noise level in most bins. The fits reach $\snreal\approx40$--82 (median 55), a median factor of 1.8 below the \sn\ adopted in the likelihood. The velocity grid extends from $-675$ to $+675~\mathrm{km\,s^{-1}}$ with $\Delta v=45~\mathrm{km\,s^{-1}}$ (31 bins). The range is wide enough to include the wings of the LOSVDs, and the bin width samples the instrumental FWHM ($\approx170~\mathrm{km\,s^{-1}}$) with almost four bins. The sensitivity to $\Delta v$ is tested in Appendix~\ref{appendix:velscale}. Figure~\ref{fig:fits} shows the fit to the central spectrum.

\begin{figure*}[!htbp]
\sidecaption
\parbox[b]{12cm}{
\includegraphics[width=12cm]{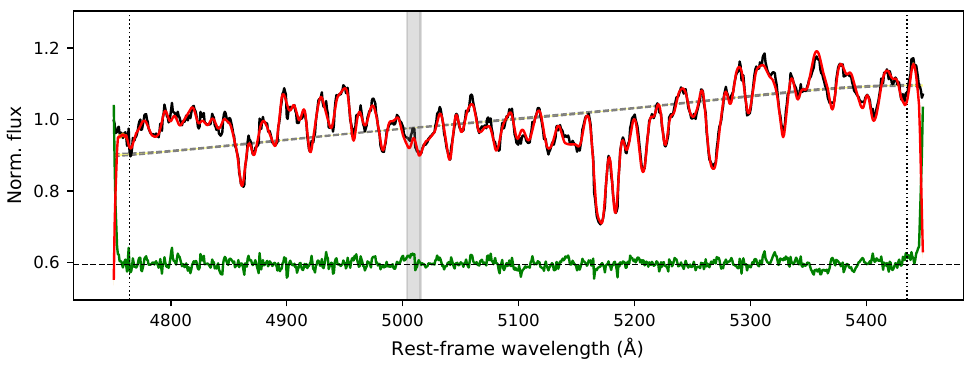}\\
\includegraphics[width=12cm]{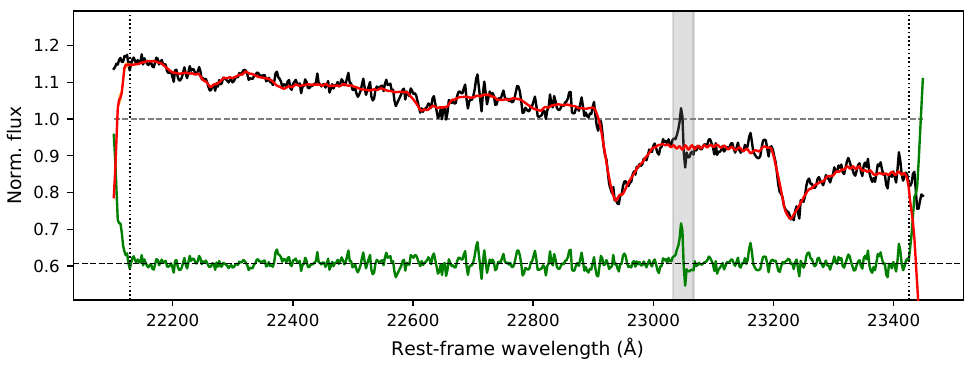}}
\caption{Spectral fits for the central \textsc{PowerBin} (bin~0) in the MUSE (top) and SINFONI (bottom) datasets. The observed spectrum is shown in black and the best-fitting model in red. The multiplicative continuum polynomial is indicated by the dashed curve and, when resolved, by a semi-transparent yellow band spanning its 16th--84th percentile interval; if this interval is narrower than the plotting line width it collapses visually to a single dashed line (and the yellow band is not apparent). The dotted vertical lines mark the fitted wavelength range, while grey shaded regions indicate masked wavelengths excluded from the fit. Residuals (data minus model) are shown in green with a vertical offset for clarity.}
\label{fig:fits}
\end{figure*}

\subsection{SINFONI observations and analysis set-up}

We analysed the adaptive-optics-assisted SINFONI \citep{Eisenhauer2003} observations of FCC~47 obtained in Programme 092.B-0892 (PI: M.~Lyubenova) and presented by \citet{Lyubenova2019}. The observations used laser guide star adaptive optics with the galaxy nucleus as the tip-tilt reference and the $K$-band grating (1.95--2.45~$\mu$m), which provides a resolution of $R\sim3500$ (6.2~\AA\ FWHM measured on sky lines), over a $3\arcsec\times3\arcsec$ field of view sampled at $0\farcs05\times0\farcs10$ and reconstructed onto $0\farcs05\times0\farcs05$ spaxels (Fig.~\ref{fig:fcc47_image}). \citet{Lyubenova2019} derived the stellar kinematics with pPXF from Voronoi-binned spectra at $\sn\approx40$, fitting 2.10--2.36~$\mu$m with seven K and M giant template stars observed with the same set-up and a sixth-order polynomial. \citet{Lyubenova2019} published the $V$ and $\sigma$ maps; the corresponding $h_3$ and $h_4$ maps from the same pPXF analysis were provided by M. Lyubenova. These kinematics provide an independent benchmark for the present analysis.

Spatial binning is performed with \textsc{PowerBin}, adopting a target $\sn=40$ and excluding spaxels with $\sn<10$, which yields 368 bins. The \sn\ is estimated empirically from the rms residuals around a linear fit to a featureless continuum region (22400--22500~\AA\ in the observed frame, i.e. 22283--22383~\AA\ in the rest frame; see Fig.~\ref{fig:fits}). We fitted 22100--23450~\AA, masking sky residuals over 23035--23065~\AA\ and the outer 2\% of the re-binned spectral range. As stellar templates, we used the individual stellar spectra of the third data release of XSL \citep{Verro2022DR3}. Unlike the MILES models, XSL covers the $K$ band (0.35--2.48~$\mu$m), and its resolution in the near-infrared ($R\approx8000$) is higher than that of SINFONI. The library is compressed to nine principal components plus the mean template, which preserve 99.5\% of the library variance. No multiplicative polynomial is included; in tests, it did not improve the fit. The fits reach $\snreal\approx17$--72 (median 30), a median factor of 1.3 below the \sn\ adopted in the likelihood. The velocity grid extends from $-690$ to $+690~\mathrm{km\,s^{-1}}$ with $\Delta v=30~\mathrm{km\,s^{-1}}$ (47 bins), close to the native spectral sampling of the cube ($\approx32~\mathrm{km\,s^{-1}}$). The sensitivity to $\Delta v$ is tested in Appendix~\ref{appendix:velscale}. Figure~\ref{fig:fits} shows the fit to the central spectrum.

The data constrain the two GP hyperparameters very differently. The posterior of $\ell_{\rm GP}$ is only mildly shifted with respect to its prior: the median posterior values are 4.0 for MUSE and 4.1 for SINFONI, with posterior standard deviations (0.48 and 0.44) close to that of the prior (0.50), in the central as well as in the lowest-\sn\ bins. The correlation length is therefore largely set by the prior; its influence on the recovered LOSVDs is examined in Appendix~\ref{appendix:gp}. Because $\ell_{\rm GP}$ is measured in velocity bins, these values correspond to physical correlation lengths of about 180 and $120~\mathrm{km\,s^{-1}}$, respectively, which is taken into account when the two datasets are compared in Sect.~\ref{sec:matched}. The amplitude $\sigma_{\rm GP}$, in contrast, is determined by the data: its posterior medians ($\approx3$--5) lie far in the upper tail of the prior.

Convergence was verified for every spatial bin. We used the split-$\hat{R}$
statistic, which compares the variance between and within chains and approaches
unity for a converged sampler, and the effective sample size (ESS), which
estimates the number of independent draws the correlated chain is worth
\citep{GelmanRubin1992, Vehtari2021}. For the fiducial MUSE and SINFONI runs,
the largest $\hat{R}$ over all sampled and derived parameters is at most $1.01$
in $94\%$ (MUSE) and $99\%$ (SINFONI) of bins and never exceeds $1.02$, well
within the conventional convergence criterion. The median across bins of the
smallest per-bin ESS is $432$ (MUSE) and $320$ (SINFONI); for the LOSVD
amplitudes themselves the corresponding medians are $552$ and $574$. These are
comfortably sufficient for the posterior medians and 16th--84th percentile
intervals used throughout.

\section{Results}\label{section4}

All recovered LOSVDs can be explored interactively using the Interactive LOSVD Explorer\footnote{\href{https://juliala2504.github.io/FCC47-LOSVD-explorer/}{Interactive LOSVD Explorer}}, which provides an interactive visualisation of the recovered LOSVDs together with the corresponding projected kinematic maps. Instructions for using the explorer are available in the accompanying GitHub repository\footnote{\url{https://github.com/juliala2504/FCC47-LOSVD-explorer.git}}.

\subsection{\textsc{Bayes-LOSVD} reproduces established kinematics}\label{sec:kinematics}

\begin{figure*}
      \centering
      \includegraphics[height=1.27\textwidth]{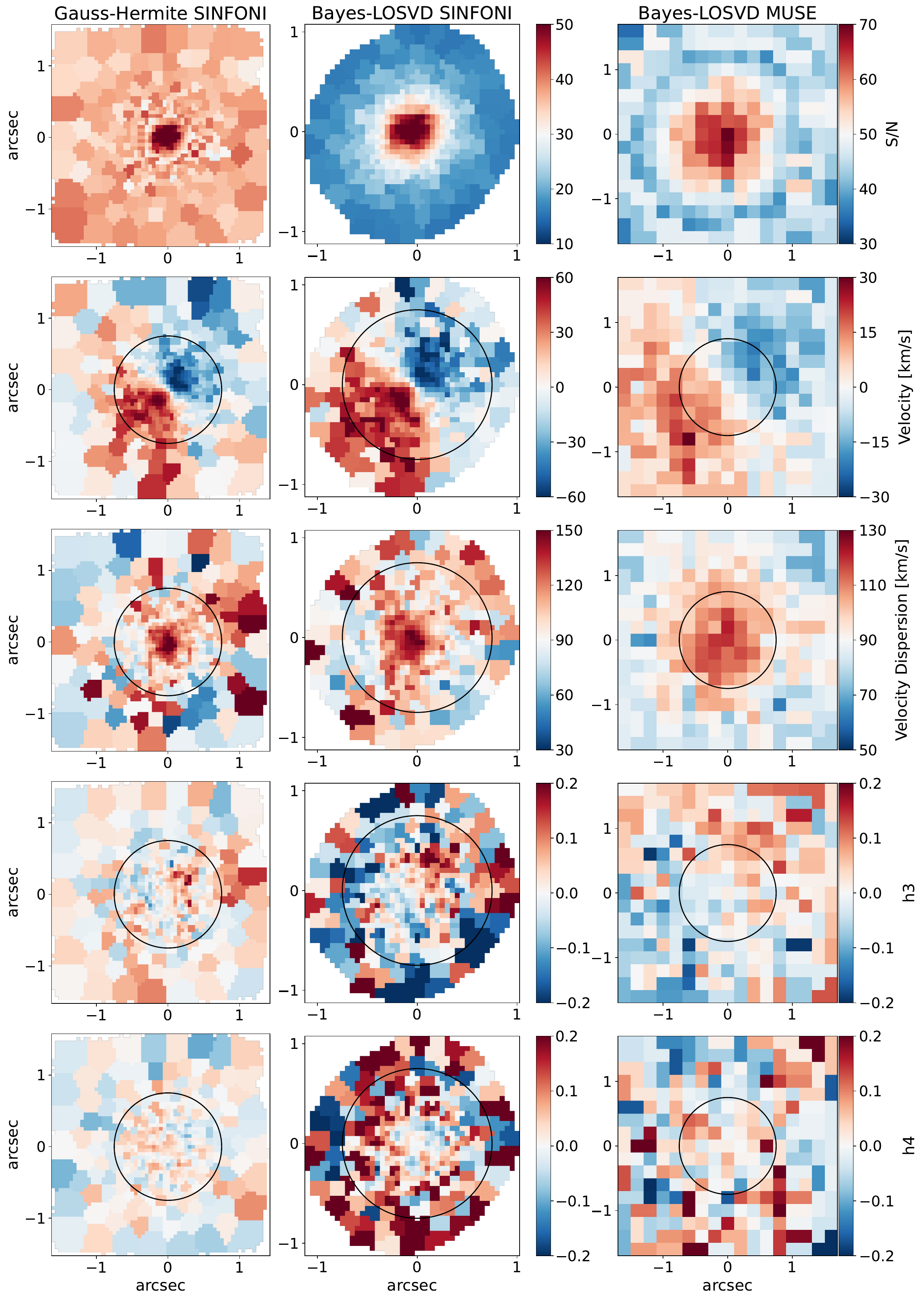}
      \caption{Comparison of the published SINFONI pPXF kinematics \citep{Lyubenova2019} (left) with the non-parametric \textsc{Bayes-LOSVD} results
      derived from the SINFONI (centre) and MUSE (right) data. From top to bottom, the panels show the \sn, velocity ($V$), velocity
      dispersion ($\sigma$), and the Gauss--Hermite moments $h_3$ and $h_4$ derived from the recovered LOSVDs. The black circle marks the
      adopted effective radius of the NSC.}
      \label{fig:ppxf_bayes}
  \end{figure*}

We first assessed whether the non-parametric analysis reproduces the established projected kinematics of FCC~47. Figure~\ref{fig:ppxf_bayes} compares the SINFONI Gauss--Hermite kinematics from \citet{Lyubenova2019} with the moments derived from the \textsc{Bayes-LOSVD} analysis of the SINFONI and MUSE observations. From top to bottom, the panels show the \sn, $V$, $\sigma$, $h_3$, and $h_4$. For all analyses, the systemic velocity of each dataset, determined from its velocity field with the \texttt{fit\_kinematic\_pa} routine \citep{Krajnovic2006}, is subtracted from $V$. The pPXF maps use the Voronoi binning from \citet{Lyubenova2019}, whereas our maps use \textsc{PowerBin} with a different \sn\ estimate and a minimum spaxel \sn\ of 10 (Sect.~\ref{section3}), so the bin geometry and the field coverage differ. For the same reason, the \sn\ values in the top row are not directly comparable: the pPXF maps show the \sn\ of the binning, close to its target of 40, whereas for \textsc{Bayes-LOSVD} we show \snreal\ (Sect.~\ref{sec:likelihood_posteriorsampling}), which is more conservative and systematically lower.

The velocity fields agree well. The SINFONI pPXF and \textsc{Bayes-LOSVD} maps show the same sense and orientation of the nuclear rotation, with the steepest velocity gradients within the NSC effective radius, and span similar velocity ranges ($-71$ to $+64$ and $-70$ to $+73~\mathrm{km\,s^{-1}}$, respectively). The MUSE map shows the same rotation pattern, but with a shallower gradient and a narrower range ($-21$ to $+41~\mathrm{km\,s^{-1}}$).

Both SINFONI analyses recover a compact central peak in the velocity dispersion, which is broader and less pronounced in the MUSE map ($\sigma\approx150$ and $\approx120~\mathrm{km\,s^{-1}}$ in the central SINFONI and MUSE bins, respectively). These differences between the two datasets are consistent with the different spatial resolution and sampling of the two instruments and are examined directly in Sect.~\ref{sec:matched}.

Within the NSC effective radius, the $h_3$ values derived from the non-parametric LOSVDs are anti-correlated with $V$ in both datasets, as in the pPXF analysis, which is the signature expected for a rotating system. The amplitudes of the \textsc{Bayes-LOSVD} moments are, however, larger than in the pPXF maps: within $R_{\rm eff}$, the median $|h_3|$ and $|h_4|$ are $\approx0.06$ for SINFONI, compared with $\approx0.03$ for pPXF, although this difference is comparable to the typical $1\sigma$ uncertainties of the \textsc{Bayes-LOSVD} moments (0.05--0.06). Outside $R_{\rm eff}$, where the \sn\ is lower, the SINFONI \textsc{Bayes-LOSVD} moments become larger and noisier (median $|h_4|\approx0.16$, predominantly positive), and $|h_4|$ is anti-correlated with \sn, indicating that the LOSVD wings are less well constrained there. Exact agreement with pPXF is not expected: pPXF fits a truncated Gauss--Hermite expansion and applies a penalty that biases the higher-order moments towards zero unless they significantly improve the fit \citep{CappellariEmsellem2004, Cappellari2017}, whereas \textsc{Bayes-LOSVD} recovers the full LOSVD first and derives the moments afterwards. The GP prior of \textsc{Bayes-LOSVD} is, however, also informative and can shape the recovered LOSVD wings in low-\sn\ bins.

The agreement in the large-scale velocity and dispersion structure demonstrates that \textsc{Bayes-LOSVD} reproduces the established nuclear kinematics of FCC~47. We therefore next examined the additional information contained in the full recovered LOSVDs.

\subsection{Non-Gaussian LOSVD structure in the SINFONI data}

\begin{figure*}
    \centering
    \includegraphics[height=0.6\textwidth]{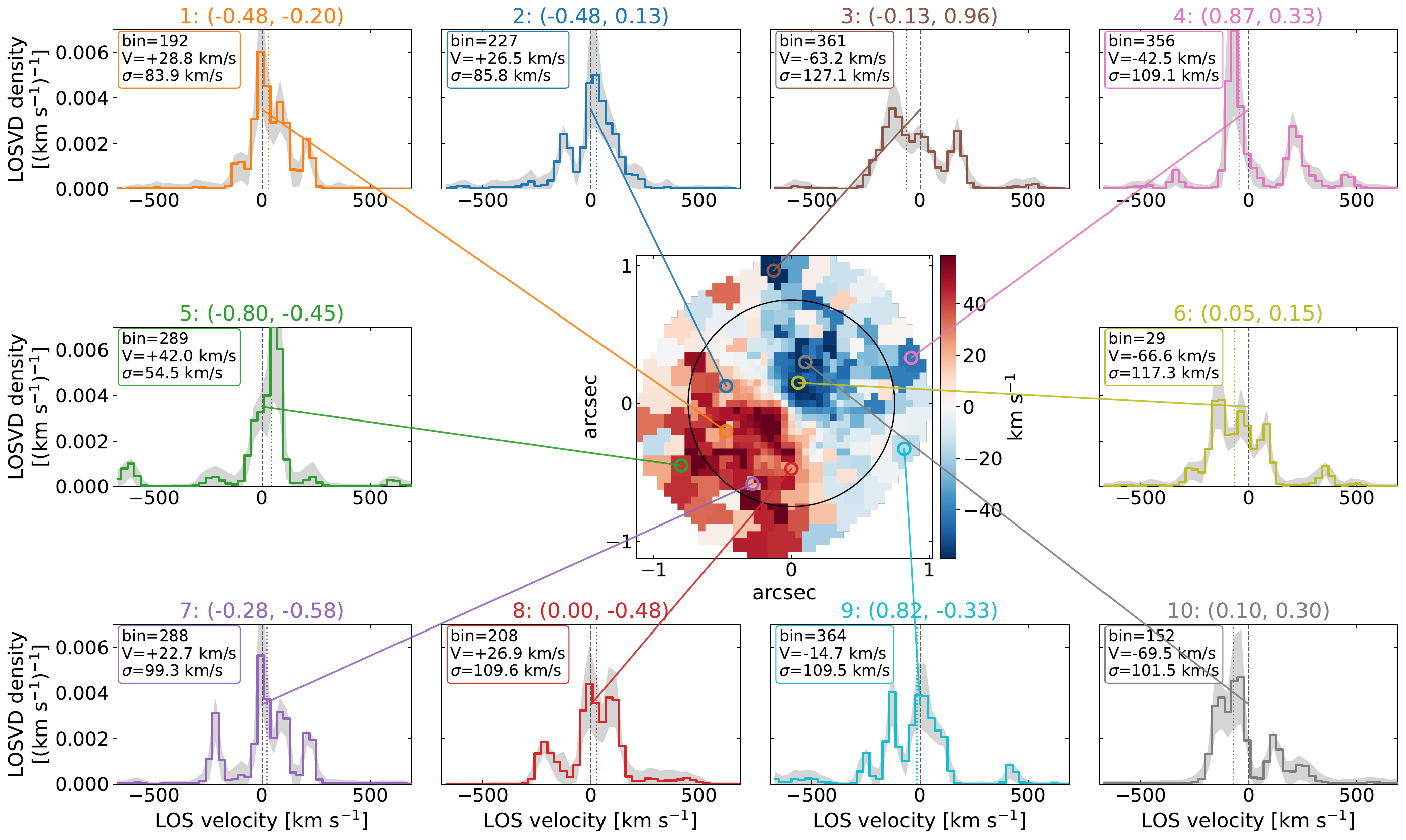}\\[5ex]
    \includegraphics[height=0.6\textwidth]{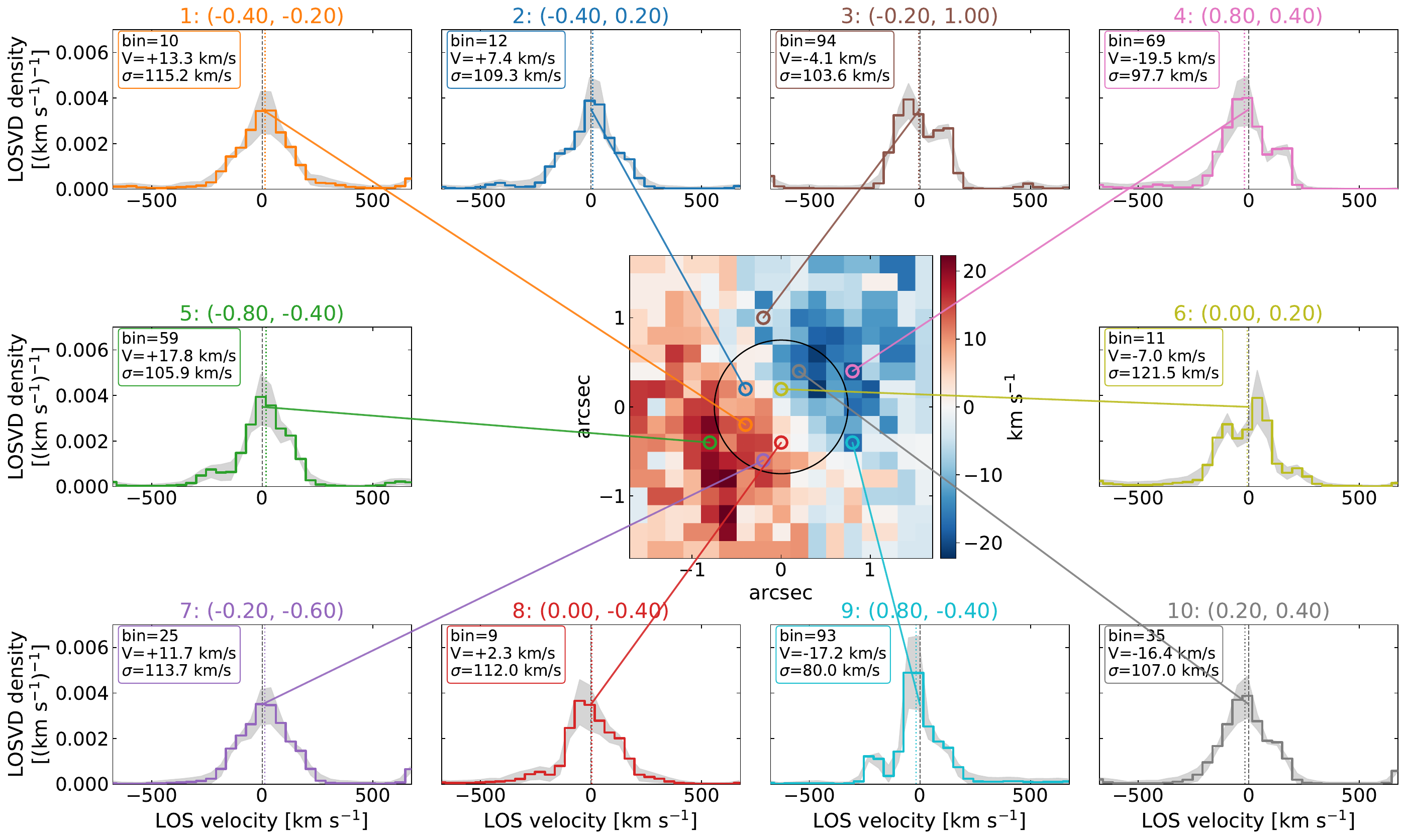}
    \caption{Representative posterior LOSVDs across the central fields of FCC~47 for SINFONI (top) and MUSE (bottom). The central panels show the posterior-median velocity maps from the \textsc{Bayes-LOSVD} fits, while the surrounding panels display the corresponding non-parametric LOSVDs. The solid coloured curves show the posterior median LOSVDs, while the grey shaded regions indicate the 16th--84th percentile credible intervals derived from the posterior samples. The LOSVDs are shown as probability densities normalised to unit area, $\int\mathcal{L}(v)\,\mathrm{d}v=1$, relative to the systemic velocity; the dashed grey lines mark the systemic velocity, and the coloured dotted lines the posterior-median velocity $V$ of each bin.}
    \label{fig:losvds}
\end{figure*}

Figure~\ref{fig:losvds} (top) shows representative LOSVDs across the SINFONI field, selected to sample both sides of the velocity field, different locations within the NSC, and the range of recovered morphologies. Again, the measured velocities $V$ and velocity dispersions $\sigma$ denote the posterior-median of the inferred distribution, with the systemic velocity subtracted. While the velocity map traces the large-scale projected velocity gradient across the nucleus, the LOSVDs reveal the distribution of stellar line-of-sight velocities within each individual spatial bin. The LOSVDs show clear departures from simple symmetric profiles throughout the central field. Several bins exhibit asymmetric wings and broad secondary structure, while the relative contributions at negative and positive velocities vary systematically across the velocity field. For example, LOSVD~2 is dominated by positive velocities while retaining a broad negative-velocity shoulder, whereas LOSVD~6 is dominated by negative velocities with additional structure at positive velocities. Such changes between opposite sides of the nucleus are consistent with the rotation pattern recovered from the projected velocity map.

The clearest result is therefore the presence of broad, spatially varying
non-Gaussian LOSVD structure in the nucleus of FCC~47. Individual LOSVDs
also contain narrower maxima and small-scale variations. However, these
detailed features are not equally prominent in neighbouring bins, and the
posterior uncertainties indicate that some of the apparent local maxima
are not statistically significant. We therefore do not interpret every
local maximum as evidence of a separate dynamical component. Instead, we
distinguished the reproducible broad LOSVD structure from finer substructure
whose physical significance requires additional tests.

\begin{figure}[!htbp]
    \centering
    \includegraphics[width=0.9\linewidth]{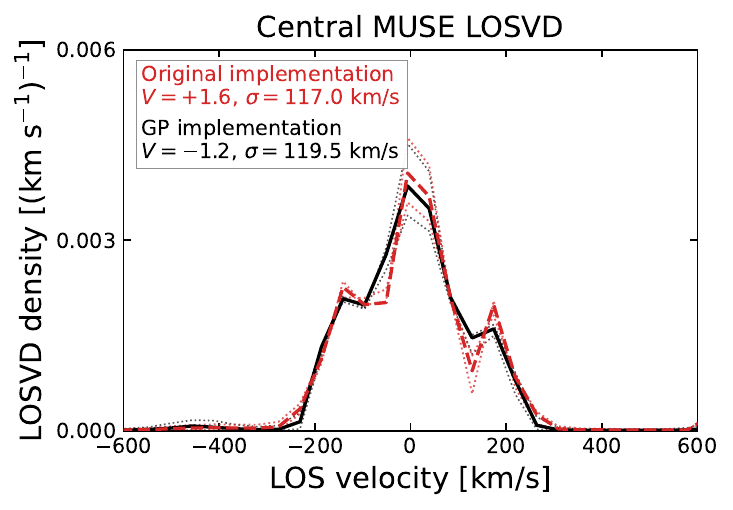}
\caption{Comparison of the central MUSE LOSVD (central $0\farcs2$ spaxel) recovered with the original implementation of \textsc{Bayes-LOSVD} \citep{Lamprecht2026} (dashed red) and with the new GP-based implementation (solid black). Dotted lines indicate the corresponding 68\% credible intervals. The quoted $V$ and $\sigma$ are posterior medians; $V$ is given relative to the systemic velocity.}
    \label{fig:muse_0}
\end{figure}

\subsection{Comparison with MUSE LOSVDs}

Figure~\ref{fig:losvds} (bottom) shows representative LOSVDs from the central MUSE field at approximately the same spatial locations as the SINFONI examples in the top panel. For each SINFONI coordinate, we selected the nearest unique MUSE bin. 

The MUSE LOSVDs recover the same broad kinematic transition across the nucleus, but their detailed shapes differ from their SINFONI counterparts. Broad non-Gaussian structure is present in both datasets at several matched locations. For example, the profiles at position~3 show extended structure on both sides of the dominant LOSVD contribution, while position~8 displays a strongly asymmetric and complex profile in both datasets. The detailed positions and relative amplitudes of individual peaks, however, are not reproduced one-to-one.
Differences between the recovered LOSVDs are expected from both the spatial and spectral characteristics of the observations. The broader MUSE PSF and larger spatial bins mix light from neighbouring regions with different projected velocity distributions, producing stronger luminosity-weighted averaging across the nuclear velocity field. In addition, the lower spectral resolution of MUSE compared with SINFONI limits the velocity structure that can be resolved in the LOSVD and can suppress narrow features \citep{Townson2026}. The two datasets also probe different wavelength regimes, with MUSE sampling the optical and SINFONI the near-infrared $K$ band. The stellar absorption features in these wavelength ranges may weight different stellar populations or evolutionary phases differently, such that the recovered LOSVDs need not represent exactly the same luminosity-weighted stellar component.

The main difference between the two datasets is thus not the presence or absence of LOSVD complexity, but the level of substructure that can be resolved. Despite the different spatial and spectral resolutions, wavelength regimes, and stellar template libraries, broad asymmetries and secondary structure persist at corresponding spatial locations. 

This does not by itself establish that the complexity is intrinsic to the local stellar velocity distributions: both instruments observe the same steep nuclear velocity gradient and are subject to spatial mixing across it, so any LOSVD structure produced by unresolved rotation would be reproduced by both. How much of the observed shape can be explained in this way is tested in Sect.~\ref{sec:gaussianmixing}.

The central MUSE LOSVD also provides a direct comparison with the original implementation of \textsc{Bayes-LOSVD} used by \citet{Lamprecht2026}; see Fig.~\ref{fig:muse_0}. Both runs fit the central $0\farcs2$ spaxel of the same MUSE dataset, which is left unbinned in both analyses, over the same wavelength range (4750--5450~\AA) and with MILES SSP templates. The original run used the simplex prior (Sect.~\ref{section2}), in which the LOSVD velocity bins are treated as independent, and was sampled with \texttt{Stan} \citep{Falcon-Barroso2021, Carpenter2017}. It further differs from the present analysis in its set-up: the LOSVD was sampled at $\Delta v=60~\mathrm{km\,s^{-1}}$ (23 bins between $\pm660~\mathrm{km\,s^{-1}}$, compared with $45~\mathrm{km\,s^{-1}}$ and 31 bins here), the template library was compressed to five instead of nine principal components, the continuum was modelled with a first-order additive rather than a fifth-order multiplicative Legendre polynomial, the [O\,{\sc iii}]\,$\lambda5007$ region was not masked, and the likelihood used the pipeline uncertainties (median \sn\ per pixel of $\approx160$) instead of an effective noise level capped at \sn$=100$. Despite these differences, the two runs recover similar broad LOSVD widths and overall asymmetric structure, including the secondary maxima near $-140$ and $+175~\mathrm{km\,s^{-1}}$, and the derived kinematics agree to within $3~\mathrm{km\,s^{-1}}$ in both $V$ and $\sigma$ ($\sigma=117.0$ and $119.5~\mathrm{km\,s^{-1}}$ for the original and the GP-based run, respectively). The detailed amplitudes of individual velocity bins and narrow local maxima differ between the runs; for example, the original run shows a deeper minimum near $+130~\mathrm{km\,s^{-1}}$. Because the two runs differ in several respects at once, this comparison tests the combined effect of implementation and set-up rather than that of the regularisation alone. We therefore regard the common broad structure as robust to these choices, while treating the finer differences as sensitive to the adopted regularisation and set-up. The sensitivity of the recovered MUSE LOSVD to the inferred GP correlation length is examined further in Appendix~\ref{appendix:gp}, where fixed- and inferred-$\ell_{\rm GP}$ configurations are compared directly.

\begin{figure*}[!htbp]
\sidecaption
\includegraphics[width=12cm]{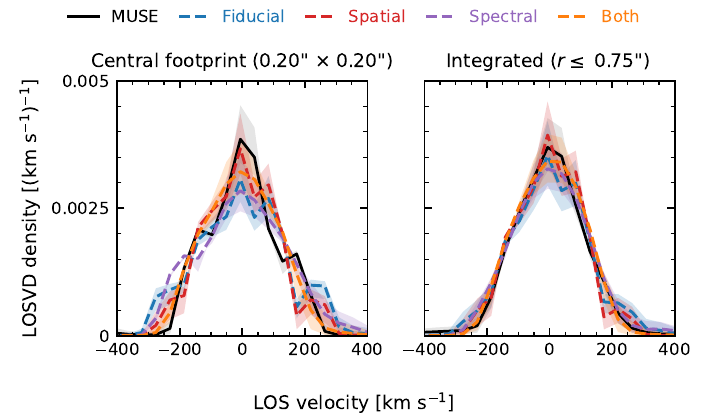}
\caption{Comparison of the LOSVD recovered from the MUSE observations (black) and those recovered from the SINFONI observations at native resolution (fiducial, blue) and after degrading them to MUSE-like conditions and repeating the complete \textsc{Bayes-LOSVD} inference: spatial resolution and sampling only (red), spectral resolution only (purple), or both (orange). Left: Flux-weighted LOSVD within a fixed $0\farcs20\times0\farcs20$ footprint centred on the nucleus. Right: Flux-weighted LOSVD integrated within a radius of $r\leq0\farcs75$, corresponding to the adopted NSC effective radius. All LOSVDs are shown relative to the systemic velocity of their dataset, as probability densities normalised to unit area. Shaded regions indicate the corresponding weighted $68\%$ credible intervals and are only indicative of the uncertainties.}
\label{fig:sinf_museconditions}
\end{figure*}

\subsection{Direct comparison of independently recovered LOSVDs}
\label{sec:matched}

The independent MUSE and SINFONI observations provide a direct test of the robustness of the recovered LOSVD morphology against differences in wavelength range, instrumental set-up, spatial and spectral resolution, and stellar template library. To isolate the effects of the different observing conditions, we degraded the SINFONI data to MUSE-like spatial and spectral resolutions before repeating the complete \textsc{Bayes-LOSVD} inference to check the reproducibility of the broad LOSVD shape. We considered three configurations in which (i) only the spatial resolution and sampling, (ii) only the spectral resolution, or (iii) both were degraded. The resulting LOSVDs were then compared with those independently recovered from the original MUSE observations.

For the spatially degraded configuration (i), we described the native SINFONI PSF by a single Gaussian with a FWHM of $0\farcs20$, following \citet{Lyubenova2019}, and convolved each wavelength plane of the cube with a Gaussian kernel of FWHM $\sqrt{0\farcs70^2-0\farcs20^2}\simeq0\farcs67$, truncated at $4\sigma$ and with the edge values of the field repeated beyond its boundaries, such that the resulting PSF matches the $0\farcs70$ FWHM of the MUSE data. The convolved cube was then rebinned from the native $0\farcs05$ sampling to the $0\farcs20$ MUSE pixel scale by summing blocks of $4\times4$ spaxels, which conserves the flux. \citet{Thater2023} model the SINFONI PSF instead as the sum of two Gaussians with FWHMs of $0\farcs14$ and $0\farcs5$, the narrower one containing 67.5\% of the light. Convolving this PSF with our kernel yields a FWHM of $0\farcs72$ and a half-light radius 4\% larger than that of the $0\farcs70$ target, a difference that is small compared with the uncertainty of the MUSE PSF. For the spectral degradation (ii), the native SINFONI spectra were broadened in logarithmic wavelength with a Gaussian kernel to reproduce the spectral resolution of the MUSE dataset, while retaining the original spatial resolution and sampling. The third configuration combined both transformations. For the spectrally degraded cubes, the LSF adopted during the \textsc{Bayes-LOSVD} inference was modified consistently with the broadening applied to the data. This ensures that the stellar templates are convolved to the effective spectral resolution of the degraded observations rather than to the native SINFONI resolution. The broadening kernel has $\sigma=64.5~\mathrm{km\,s^{-1}}$, such that the resulting instrumental resolution of the degraded cube ($\sigma_{\rm instr}=71.9~\mathrm{km\,s^{-1}}$, $R\simeq1770$) matches that of the MUSE data. For the spectrally degraded cubes we also adopted the MUSE velocity sampling ($\Delta v=45~\mathrm{km\,s^{-1}}$). Because the spectral broadening smooths the pixel noise, the spectrally degraded cube reaches a higher nominal \sn; it was therefore binned with a target of $\sn=100$ (excluding spaxels with $\sn<40$), which yields a number of bins comparable to that of the fiducial analysis (353 vs\ 368). Apart from these controlled modifications, the \textsc{Bayes-LOSVD} configuration, wavelength range, spectral masking, and regularisation were kept identical to the fiducial SINFONI analysis.

Figure~\ref{fig:sinf_museconditions} compares the MUSE LOSVD with the three SINFONI experiments and the SINFONI fiducial model. We consider two spatial scales. First, the central LOSVD is measured within a fixed $0\farcs20\times0\farcs20$ footprint centred on the nucleus, thereby comparing approximately the same physical area irrespective of the sampling of the individual cubes. This footprint contains one bin in MUSE and in the spatially re-binned SINFONI cubes, and the central $3\times3$ native-resolution spaxels (nine bins) in the fiducial and spectrally degraded SINFONI cubes. Second, we integrated the LOSVDs within $r\leq0\farcs75$, corresponding to the adopted effective radius of the FCC~47 NSC. In both cases, the integrated profile is the sum of the extracted LOSVDs rather than a fit to co-added spectra: all bins whose centres lie within the footprint or aperture contribute their posterior-median LOSVD, weighted by the mean flux per spaxel of the bin over the fitted wavelength range. The weights are therefore measured in the respective wavelength range of each instrument, and bins crossing the aperture boundary are included or excluded as a whole according to the position of their centre. No correction for PSF spill-in or spill-out is applied, so the integrated LOSVDs describe the light observed within the aperture at the spatial resolution of each dataset. For comparison, all LOSVDs are expressed as probability densities and normalised to unit area in velocity space, $\int\mathcal{L}(v)\,dv=1$. This accounts for the different velocity sampling of the fiducial and spatial-only SINFONI experiments ($\Delta v=30~{\rm km\,s^{-1}}$) and the MUSE and spectrally degraded models ($\Delta v=45~{\rm km\,s^{-1}}$). Each LOSVD is expressed relative to the systemic velocity of its own dataset, determined in the same way as for the kinematic maps (Sect.~\ref{sec:kinematics}). All SINFONI profiles are linearly interpolated onto the MUSE velocity grid before the comparison, and all similarity metrics quoted below are evaluated on that grid, i.e. over the full $\pm675~\mathrm{km\,s^{-1}}$ range and not only over the plotted interval. We restricted the x-axis to velocities between $-400$ and $400~\mathrm{km\,s^{-1}}$ to highlight differences between the LOSVDs; outside this range, the recovered profiles are essentially flat.

We quantified their similarity using both the Pearson correlation coefficient and the integrated $L_1$ distance,
\begin{equation}
L_1=\int \left|\mathcal{L}_{\rm MUSE}(v)-\mathcal{L}_{\rm SINFONI}(v)\right|\,dv .
\end{equation}
The Pearson coefficient $r_P$ primarily measures agreement in the morphology of the profiles, whereas $L_1$ measures their integrated absolute difference between the unit-area-normalised probability densities.

As a reference scale for both metrics, we compared each MUSE profile with a Gaussian of the same mean velocity and dispersion, which yields $r_P=0.968$ and $L_1=0.263$ in the central footprint and $r_P=0.972$ and $L_1=0.268$ within $r\leq0\farcs75$. A SINFONI profile with a smaller $L_1$ therefore describes the MUSE LOSVD better than this Gaussian does.

The systemic velocities derived for the four SINFONI experiments agree to within $3~\mathrm{km\,s^{-1}}$, showing that neither the spatial nor the spectral degradation alters the velocity zero point, and in the systemic frame the centroids of all SINFONI profiles agree with the corresponding MUSE profiles to within $6~\mathrm{km\,s^{-1}}$. As a check, we also allowed an additional constant shift chosen to minimise the $L_1$ distance; the preferred shifts are $\leq17~\mathrm{km\,s^{-1}}$, well below half a MUSE velocity bin, and change the similarity metrics quoted below by at most 0.02 in $r_P$ and 0.06 in $L_1$.

The comparison within the central footprint shows that the characteristic non-Gaussian LOSVD morphology is preserved under all three transformations (Fig.~\ref{fig:sinf_museconditions}, left). The fiducial SINFONI model has a Pearson correlation coefficient of $r_P=0.919$ with the MUSE profile and an integrated $L_1$ distance of $0.387$. The spatially degraded SINFONI LOSVD gives $r_P=0.943$ and $L_1=0.294$, and degrading only the spectral resolution gives $r_P=0.952$ and $L_1=0.285$. The closest agreement is obtained when both the spatial and spectral observing conditions are matched, for which the correlation increases to $r_P=0.975$ and the $L_1$ distance decreases to $0.205$; only in this case is the SINFONI profile closer to the MUSE LOSVD than the Gaussian reference ($L_1=0.263$). The combined degradation thus gives the closest overall agreement while retaining the broad asymmetric structure of the LOSVD, although the height and width of the main peak are matched most closely by the spatially degraded profile. The weak secondary maxima of the central MUSE LOSVD near $-140$ and $+175~\mathrm{km\,s^{-1}}$, which both implementations recover from the MUSE data (Fig.~\ref{fig:muse_0}), have only partial counterparts in the SINFONI data. At native resolution, the central SINFONI LOSVD shows a similar feature on the negative-velocity side, near $-130~\mathrm{km\,s^{-1}}$, whereas on the positive-velocity side its secondary maximum lies near $+230~\mathrm{km\,s^{-1}}$ and is accompanied by a further maximum near $+85~\mathrm{km\,s^{-1}}$. This offset cannot be removed by a simple narrowing of the SINFONI profile, and after the combined degradation the SINFONI LOSVD is single-peaked. Both datasets therefore indicate weak structure on either side of the main peak, but its exact velocities and amplitudes are not reproduced between them, and we regard these narrow features as tentative.

The agreement becomes even stronger when integrating over the NSC effective radius (Fig.~\ref{fig:sinf_museconditions}, right). The fiducial SINFONI model has $r_P=0.984$ and $L_1=0.188$. The spatial-only, spectral-only, and combined cases yield $r_P=0.983$, $0.991$, and $0.993$, respectively, with corresponding $L_1$ distances of $0.178$, $0.131$, and $0.125$. Thus, all SINFONI profiles are closer to the MUSE LOSVD within this aperture than the Gaussian reference ($L_1=0.268$) and recover essentially the same large-scale LOSVD shape, with the smallest integrated difference obtained when both spatial and spectral conditions are matched. The improvement relative to the central footprint further shows that most of the residual discrepancies are associated with the detailed sampling of the innermost region rather than with the overall velocity distribution of the NSC.

The fiducial SINFONI LOSVD has the largest second-moment dispersion of the SINFONI profiles in both panels of Fig.~\ref{fig:sinf_museconditions}, although the instrumental broadening is accounted for in all fits. Two control runs identify the origin of this difference. First, part of it arises from the velocity sampling: repeating the fiducial analysis at native resolution with $\Delta v=45~\mathrm{km\,s^{-1}}$ lowers the second-moment dispersion of the central-footprint LOSVD from 153 to 148--150~km\,s$^{-1}$, compared with 143~km\,s$^{-1}$ for the spectral-only case. Second, the spectral degradation leaves the core of the LOSVD unchanged (the Gauss--Hermite dispersion of the central bin is $\simeq149$~km\,s$^{-1}$ before and after the degradation at $\Delta v=45~\mathrm{km\,s^{-1}}$), but reduces the weight in the red wing between $+180$ and $+320~\mathrm{km\,s^{-1}}$ by 20--25\%, whereas the blue wing is not reduced. Such a one-sided change cannot result from an error in the width of a Gaussian LSF, which would enter the fiducial and the degraded fits identically. It instead points either to low-amplitude structure in the red wing that is resolved only at the native SINFONI resolution, or to the non-Gaussian and partly asymmetric shape of the SINFONI LSF, which varies with wavelength and detector position \citep{Kakkad2022} and is not captured by our Gaussian LSF model; data with a winged LSF fitted with Gaussian-LSF templates yield systematically larger dispersions \citep{Simon2026}, and the relative importance of such LSF features decreases after convolution with the broadening kernel. The LSF treatment of the degraded cubes itself behaves as expected: fitting the spectrally degraded cube with the native instead of the broadened LSF increases the dispersion from 143 to 156~km\,s$^{-1}$, in agreement with the 157~km\,s$^{-1}$ expected from adding the broadening kernel in quadrature.

\subsection{Origin of the broad aperture-integrated LOSVD}
\label{sec:gaussianmixing}

The comparison of the independently analysed MUSE and SINFONI observations shows that the broad, asymmetric central LOSVD is reproducible across different wavelength ranges, instrumental set-ups, spatial resolutions, and stellar template libraries. However, both instruments observe the same galaxy and therefore cannot by themselves distinguish whether the observed LOSVD shape reflects intrinsically non-Gaussian stellar velocity distributions or instead arises from spatial mixing across the steep central velocity gradient of the FCC~47 nucleus. Such mixing produces a superposition of Gaussians in the aperture, which can be non-Gaussian even if every local LOSVD is Gaussian.

To investigate this, we constructed a simple forward model in which the LOSVD at every spatial position is assumed to be a single Gaussian,
\begin{equation}
    \mathcal{L}(v|\mathbf{x}) =
    \mathcal{N}\!\left(v;V(\mathbf{x}),\sigma(\mathbf{x})\right),
\end{equation}
where $V(\mathbf{x})$ and $\sigma(\mathbf{x})$ are the Gauss--Hermite velocity and dispersion (posterior means) of the bin containing $\mathbf{x}$, taken from the recovered kinematic maps. The aperture-integrated LOSVD is then obtained as the flux-weighted sum
\begin{equation}
    \mathcal{L}_{\rm ap}(v)\propto
    \sum_{\mathbf{x}}F(\mathbf{x})
    \mathcal{L}(v|\mathbf{x}),
\end{equation}
evaluated over all spaxels within a radius of $0\farcs50$, where the NSC is expected to dominate the kinematics, and compared with the sum of the recovered posterior-median LOSVDs over the same spaxels, in which each spaxel contributes the LOSVD of its bin weighted by its own flux. Both profiles are normalised to unit area and expressed relative to the systemic velocity of each dataset.

Because $V(\mathbf{x})$ and $\sigma(\mathbf{x})$ are measured from the observed, PSF-convolved data, we constructed the forward model directly from the recovered kinematic maps without an additional PSF convolution. Convolving the flux map and the flux-weighted model LOSVD cube with the instrumental PSF before the aperture integration changes $L_1$ by at most 0.002.

An important limitation of this construction is that it is not fully
independent of the quantity it is meant to test. The dispersion field $\sigma(\mathbf{x})$ is itself measured from the recovered non-parametric LOSVDs, so any bin whose LOSVD is intrinsically broad or non-Gaussian enters the mixture with a correspondingly inflated $\sigma$. The forward model can therefore establish how much of the aperture-integrated structure follows from the spatial variation of the first two moments across the aperture, but it cannot by
itself separate `broad because of mixing' from `broad because the local LOSVDs
are broad'. A fully independent version of this test would require a spatially
constant intrinsic dispersion, or one predicted by a dynamical model rather than
measured from the same data; we defer this to the orbit-based modelling discussed
in Sect.~\ref{section5}. Because the mixture inherits any intrinsic local broadening, its agreement with the data should be read as an upper limit on what spatial mixing alone can explain, and the remaining differences as a lower limit on the structure that requires an additional explanation.

\begin{figure*}[!t]
\sidecaption
\includegraphics[width=12cm]{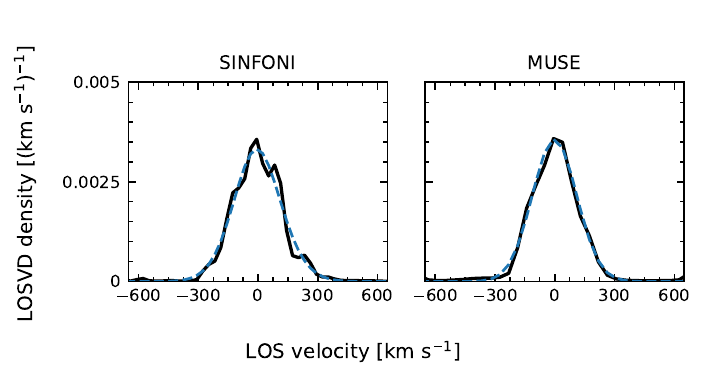}
\caption{Forward-model test of the origin of the broad central LOSVD within a radius of $0\farcs50$ for SINFONI (left) and MUSE (right). The black curves show the flux-weighted sum of the recovered posterior-median LOSVDs, and the dashed blue curves the forward models in which each spaxel is represented by a single Gaussian LOSVD with the Gauss--Hermite velocity and dispersion of its bin in our fiducial models, without an additional PSF convolution. All profiles are shown as probability densities normalised to unit area, relative to the systemic velocity of each dataset.}
    \label{fig:gaussianmixing}
\end{figure*}

Figure~\ref{fig:gaussianmixing} compares the resulting Gaussian-mixture models with the aperture-integrated \textsc{Bayes-LOSVD} profiles. For MUSE, the mixture closely reproduces the recovered profile ($r_P=0.996$, $L_1=0.104$), with differences below 10\% of the peak density at all velocities. For SINFONI, the mixture reproduces the overall width and velocity extent of the profile ($r_P=0.988$, $L_1=0.145$), but not its finer structure: the recovered LOSVD has a sharper main peak, a secondary maximum near $+80~\mathrm{km\,s^{-1}}$ separated from it by a shallow minimum near $+50~\mathrm{km\,s^{-1}}$, a steeper decline between about $+110$ and $+180~\mathrm{km\,s^{-1}}$, and weak shoulders near $-130$ and $+250~\mathrm{km\,s^{-1}}$. These differences reach up to 13\% of the peak density. Within $r\leq0\farcs75$, the agreement is slightly closer ($L_1=0.136$ for SINFONI and $0.087$ for MUSE). Whether the residual SINFONI structure requires additional kinematic substructure is discussed in Sect.~\ref{sec:physinterp}.

\section{Discussion}\label{section5}

\subsection{Robust evidence of complex nuclear LOSVDs}

The principal result of this work is that broad, asymmetric LOSVD morphology is recovered independently with two instruments and two implementations of \textsc{Bayes-LOSVD}. While the original MUSE analysis identified complex LOSVDs in the nucleus of FCC~47 \citep{Lamprecht2026}, the new GP-based implementation recovers the same overall morphology in both the optical MUSE and near-infrared SINFONI observations. Establishing this robustness is essential if the full LOSVDs are to be used as constraints in dynamical modelling, where their velocity-space structure provides information on the underlying orbital distribution.

The strongest evidence for this robustness comes from the matched comparisons in Figs.~\ref{fig:muse_0} and \ref{fig:sinf_museconditions}. Once the SINFONI observations are matched to the MUSE spatial and spectral resolution, aperture, and velocity sampling, the independently recovered LOSVDs show closely comparable broad shapes. This agreement is obtained despite differences in instrument, wavelength range, spectral features, and stellar template approach (MILES SSPs for MUSE and individual XSL stellar spectra for SINFONI). We therefore regard the broad LOSVD morphology as a robust observational result and conclude that the GP-based implementation reliably recovers this velocity-space information across independent datasets. We stress that this is a statement about the reproducibility of the observed LOSVD, not about its physical origin; the latter is addressed in Sect.~\ref{sec:physinterp}.

\subsection{Sensitivity to resolution, regularisation, and velocity sampling}

The detailed appearance of the recovered LOSVDs depends on the spatial and spectral information retained by the observations. Owing to its higher spatial and spectral resolution, SINFONI recovers more fine-scale structure within the central arcsecond, whereas the MUSE LOSVDs appear smoother. The matched comparison shows that much of this difference is reduced once the SINFONI data are degraded to MUSE-like spatial and spectral conditions, highlighting the important role of observational resolution and spatial mixing in shaping the recovered LOSVDs.

Additional smoothing is introduced by the inference itself through the GP prior and the adopted velocity discretisation. Rather than imposing a fixed regularisation strength, the GP correlation length, $\ell_{\rm GP}$, is inferred independently for each spatial bin, allowing the degree of smoothing to adapt to the local data quality. To assess how strongly this choice affects the recovered LOSVDs, Appendix~\ref{appendix:gp} compares the fiducial inferred-$\ell_{\rm GP}$ configuration with fits using fixed correlation lengths. These tests show that the treatment of $\ell_{\rm GP}$ primarily affects small-scale velocity-space structure, while leaving the broad LOSVD morphology and integrated kinematics essentially unchanged. Similarly, Appendix~\ref{appendix:velscale} tests the sensitivity to the adopted velocity sampling by repeating the SINFONI and MUSE analysis with different LOSVD velocity-bin widths. The broad asymmetric morphology persists over the tested range, although increasingly coarse sampling suppresses narrow local extrema.

These tests establish a clear distinction between robust and resolution-sensitive information in the recovered LOSVDs. The broad asymmetric structure persists across changes in spatial and spectral resolution, GP regularisation, and velocity sampling, whereas individual narrow maxima and low-amplitude fluctuations are substantially more sensitive to these choices. These narrow features should therefore be interpreted more cautiously.

\subsection{Physical interpretation of the recovered LOSVDs}\label{sec:physinterp}

The forward-modelling experiment (Sect.~\ref{sec:gaussianmixing}) shows that much of the broad aperture-integrated LOSVD is consistent with unresolved rotation and spatial mixing across the steep velocity gradient of the kinematically decoupled nucleus. The observed LOSVD should therefore not be interpreted as direct evidence for intrinsically non-Gaussian local velocity distributions or multiple dynamical components: much of its shape can be reproduced by the superposition of locally Gaussian velocity distributions with different mean velocities within the finite spatial resolution of the observations. Because the local dispersions entering the mixture are themselves measured from the recovered LOSVDs, the model inherits any intrinsic local broadening, and its agreement with the data is an upper limit on what spatial mixing alone can explain; a genuinely independent decomposition requires a dynamical model.

This result is particularly relevant for the FCC~47 NSC. Its strong nuclear velocity gradient means that a finite aperture combines stars sampling different parts of the velocity field, naturally broadening and distorting the integrated LOSVD even if the local velocity distributions are comparatively simple. Individual asymmetries or secondary structures in an aperture-integrated LOSVD therefore cannot be mapped directly onto distinct stellar or orbital components.

At the same time, the Gaussian-mixture model does not reproduce all of the structure recovered at the higher spatial and spectral resolution of SINFONI, in particular the sharper main peak, the secondary maximum near $+80~\mathrm{km\,s^{-1}}$, and the steeper decline of the red wing. The secondary maximum is also present in the central SINFONI LOSVD at native spectral resolution, but not after the spectral degradation (Fig.~\ref{fig:sinf_museconditions}). These residuals leave room for intrinsically non-Gaussian local LOSVDs, multiple orbital populations, or other kinematic substructure within the NSC, although the present analysis cannot distinguish between these possibilities, and features of this amplitude are also sensitive to the regularisation and velocity sampling (Appendices~\ref{appendix:gp} and \ref{appendix:velscale}).

The two diagnostics in Appendix~\ref{appendix:coherence} address complementary
aspects of this question and give different answers, which we distinguish
explicitly. The velocity-quantile maps test for spatial coherence, i.e.
whether the LOSVD width and wing asymmetry are organised into extended structures
on the sky. Apart from the central increase in width, which follows the central dispersion peak, and a wing asymmetry that follows the rotation in the same way as $h_3$, no obvious extended pattern is detected in these maps. 
The standardised residual heatmaps instead test for velocity-space
recurrence, i.e. whether comparable deviations from a smooth profile appear at
similar line-of-sight velocities in many bins; here the central, high-\sn\
SINFONI bins do show repeated structure. Taken together, the finer non-Gaussian
features are therefore not confined to isolated bins, but nor do they trace a
spatially contiguous kinematic component that could be identified on the sky. 
We note that part of the recurrence could be related to unaccounted-for sky residuals, which would appear as spatially uniform features at a fixed line-of-sight velocity. We therefore regard the residual structure as potentially informative, but not yet uniquely interpretable.

Taken together, these tests establish a hierarchy in the dynamical information contained in the recovered LOSVDs. The broad velocity-space structure is robust across independent instruments and implementations and remains stable against changes in observational resolution, GP regularisation, and velocity sampling. Much of this structure is consistent with the projected signature of unresolved rotation and spatial mixing within the NSC. Finer residual structure is less robust and may contain additional information on the intrinsic orbital structure of the nucleus, but cannot yet be assigned to specific dynamical components.

This distinction is particularly important for subsequent dynamical modelling. The LOSVD is a luminosity-weighted projection of the underlying orbital distribution and cannot uniquely identify individual orbital families by itself. Its full shape nevertheless can provide richer constraints on the orbital distribution than low-order kinematic moments alone \citep[e.g.][]{Reiter2025}.

When the recovered LOSVDs are used as such constraints, it has to be taken into account that the posterior LOSVD bins are correlated and constrained to sum to unity: treating them in orbit-based models as independent data points with marginal uncertainties would discard this structure and effectively reuse the extraction prior as data. A covariance-aware comparison, a consistent PSF and aperture projection, and separate luminosity weighting for the optical and near-infrared data are therefore the next steps. The purpose of establishing the observational robustness of the LOSVDs in this work is not to associate individual LOSVD features directly with specific stellar components, but to determine which velocity-space information can be used reliably as a constraint on dynamical models. Orbit-based modelling of the full recovered LOSVDs will be required to determine whether the remaining structure is associated with distinct orbital populations, to establish the dynamical structure of the FCC~47 NSC, and to test whether the full LOSVDs improve the constraints on its central black hole mass.

A further avenue for improving the recovery of subtle LOSVD structure is to incorporate spatial correlations directly into the spectral inference. Three-dimensional full-spectrum fitting methods model the spatial and spectral dimensions simultaneously, allowing neighbouring spectra to constrain the recovered kinematics \citep{Jethwa2026}. Such approaches may improve the robustness of low-amplitude LOSVD features while preserving the broad velocity-space structure recovered here.

\section{Conclusions}\label{section6}

We have applied the GP-based implementation of \textsc{Bayes-LOSVD} to recover non-parametric stellar LOSVDs in the nuclear region of FCC~47 from independent optical MUSE and near-infrared SINFONI observations. Our aim was to establish which features of the recovered LOSVDs are sufficiently robust across implementations, datasets, and observing conditions to provide reliable constraints on the dynamical structure of the FCC~47 nucleus. Our main conclusions are as follows:

\begin{enumerate}
    \item The projected velocity and velocity-dispersion fields
    recovered with \textsc{Bayes-LOSVD} are consistent with the
    published SINFONI pPXF kinematics, demonstrating that the
    non-parametric analysis reproduces the established large-scale
    nuclear kinematics.

    \item Both MUSE and SINFONI recover broad asymmetric LOSVD morphology across the nucleus. The central MUSE LOSVD obtained with the new implementation also reproduces the same broad morphology and the secondary maxima recovered with the original version of the code, demonstrating that the broad structure is robust to the change in \textsc{Bayes-LOSVD} regularisation framework, whereas the secondary maxima also depend on the velocity sampling (Appendix~\ref{appendix:velscale}).

\item Controlled degradation experiments show that both spatial and spectral resolution affect the detailed appearance of the recovered LOSVD. Degrading the SINFONI data spatially or spectrally individually preserves the broad LOSVD morphology, while the closest agreement with the MUSE LOSVD is obtained when both spatial and spectral conditions are matched. Within the NSC effective radius, the independently recovered LOSVDs agree closely, and more closely with each other than the MUSE LOSVD agrees with a Gaussian of the same mean velocity and dispersion. The broad LOSVD morphology is therefore reproducible across independent datasets despite their different wavelength regimes, instrumental configurations, and stellar template approaches (MILES SSPs and individual XSL stellar spectra). The weak secondary maxima of the central MUSE LOSVD, in contrast, have only partial counterparts in the SINFONI data and remain tentative.

    \item A simple forward model in which each spatial element is represented by a single Gaussian LOSVD with the locally measured velocity and dispersion reproduces most of the broad aperture-integrated LOSVD in both datasets. This indicates that unresolved rotation and spatial mixing can account for much of the observed broad LOSVD morphology. Because the model inherits the locally measured dispersions, this is an upper limit on the contribution of mixing, and the remaining residuals in the SINFONI profile show that additional kinematic substructure cannot be excluded.

    \item Sensitivity tests show that the broad LOSVD morphology is stable against reasonable choices of GP regularisation and velocity discretisation. These modelling choices primarily affect the narrowest velocity-space features. Together with the spatial- and spectral-resolution tests, this indicates that the broad LOSVD morphology is considerably more robust than individual narrow maxima or low-amplitude fluctuations.

    \item Apart from the central increase in LOSVD width and a wing asymmetry that follows the rotation in the same way as $h_3$, no obvious extended pattern is detected in the LOSVD width and wing-asymmetry maps. Comparable deviations from a smooth profile do, however, recur at similar line-of-sight velocities across many of the central, high-\sn\ SINFONI bins. Since part of this recurrence is expected from the construction of the diagnostic and part may be caused by sky residuals, these features cannot yet be assigned to a distinct kinematic component.

\end{enumerate}

The reproducibility established here is a prerequisite for using the detailed LOSVDs as dynamical constraints rather than interpreting individual features directly as distinct stellar components. The next step is to incorporate the full recovered LOSVDs into Schwarzschild orbit-superposition models of FCC~47 in order to determine whether the observed LOSVD structure beyond that expected from Gaussian spatial mixing requires additional orbital complexity. Applying the same methodology to a larger sample of Fornax galaxy nuclei will further establish the potential of non-parametric LOSVDs for studying the dynamical assembly of NSCs.

\begin{acknowledgements}

This research was supported by the MUNI Award in Science and Humanities MUNI/I/1762/2023. This work is based on observations collected at the European Organisation for Astronomical Research in the Southern Hemisphere under ESO programmes 092.B-0892 and 60.A-9192. JFB acknowledges support from the PID2022-140869NB-I00 grant from the Spanish Ministry of Science and Innovation. KF acknowledges funding from the European Union's Horizon Europe research and innovation programme under the Marie Sk\l{}odowska-Curie grant agreement No 101103830. MM acknowledges support from the UK Science and Technology Facilities Council through grant ST/Y002490/1. This research made use of \textsc{NumPyro} \citep{Phan2019}.

\end{acknowledgements}

\bibliographystyle{aa}   
\bibliography{References}

\begin{appendix}
\section{Sensitivity to the GP correlation length}
\label{appendix:gp}

The GP correlation length, $\ell_{\rm GP}$, sets the characteristic velocity scale over which neighbouring velocity bins are correlated and therefore determines the degree of regularisation in the recovered LOSVD. Smaller values permit more rapidly varying velocity distributions, whereas larger values favour smoother profiles. As defined in Sect.~\ref{section2}, $\ell_{\rm GP}$ is dimensionless and expressed in units of velocity bins, so the corresponding physical scale is $\ell_{\rm GP}\Delta v$ and differs between the two datasets even at fixed $\ell_{\rm GP}$. In the fiducial analysis, $\ell_{\rm GP}$ is treated as a free GP hyperparameter and inferred jointly with the LOSVD and the other model parameters from the posterior distribution, such that the data determine the preferred correlation scale in each spatial bin.

\begin{figure}[!htbp]
    \centering
    \includegraphics[width=\linewidth]{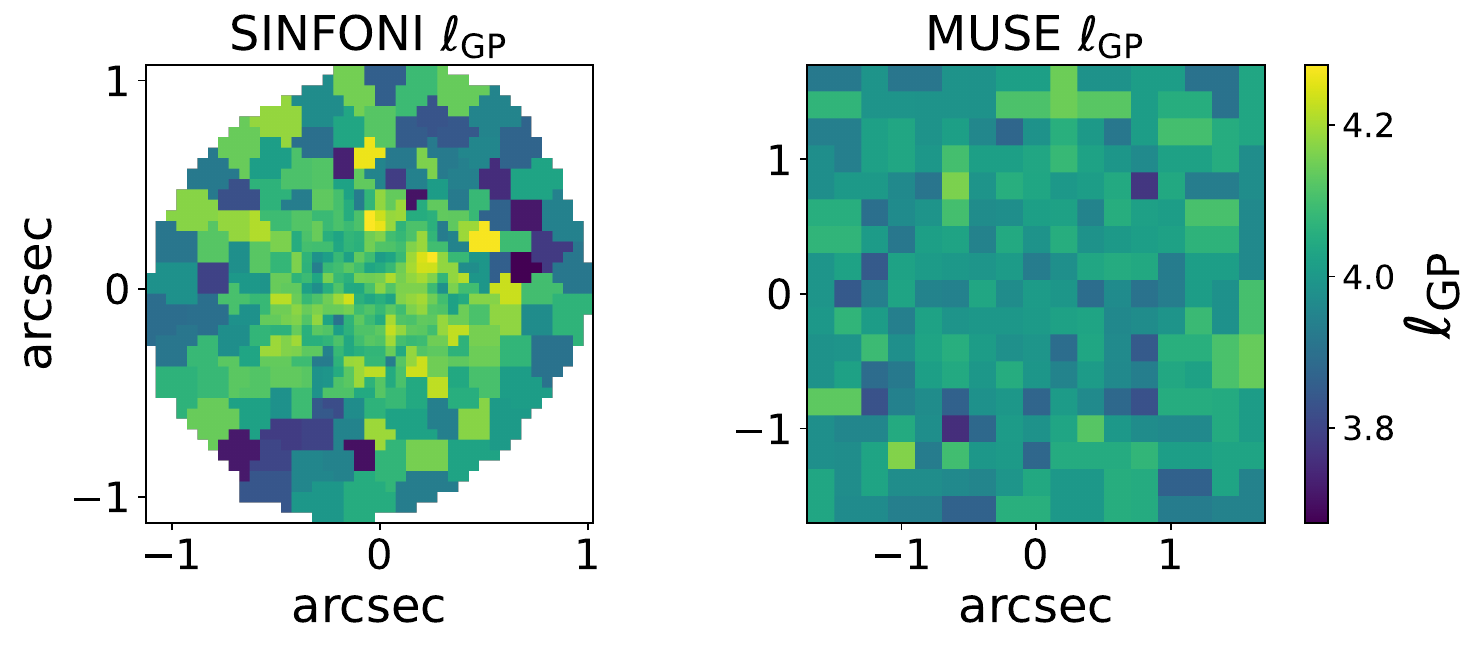}
    \caption{
    Maps of the inferred GP correlation length, $\ell_{\rm GP}$, in units of velocity bins, for the SINFONI (left) and MUSE (right) observations.
    }
    \label{fig:hyperparameters}
\end{figure}

Figure~\ref{fig:hyperparameters} shows the inferred values of $\ell_{\rm GP}$ across the SINFONI and MUSE fields. In both datasets, the inferred correlation lengths cluster around $\ell_{\rm GP}\approx4$ with only modest spatial variations: the across-bin median of the posterior mean is $4.00$ for MUSE and $4.09$ for SINFONI, corresponding to physical correlation lengths of about $180$ and $120~\mathrm{km\,s^{-1}}$ for the respective velocity samplings of $\Delta v=45$ and $30~\mathrm{km\,s^{-1}}$, indicating that the inference converges to a similar level of regularisation despite the different instrumental characteristics. The somewhat patchier appearance of the SINFONI map most likely reflects its higher spatial resolution and the independent inference of $\ell_{\rm GP}$ in each spatial bin, while the smoother MUSE distribution is consistent with the stronger spatial averaging introduced by the broader PSF and larger effective apertures.

\begin{figure}[!htbp]
    \centering
    \includegraphics[width=\linewidth]{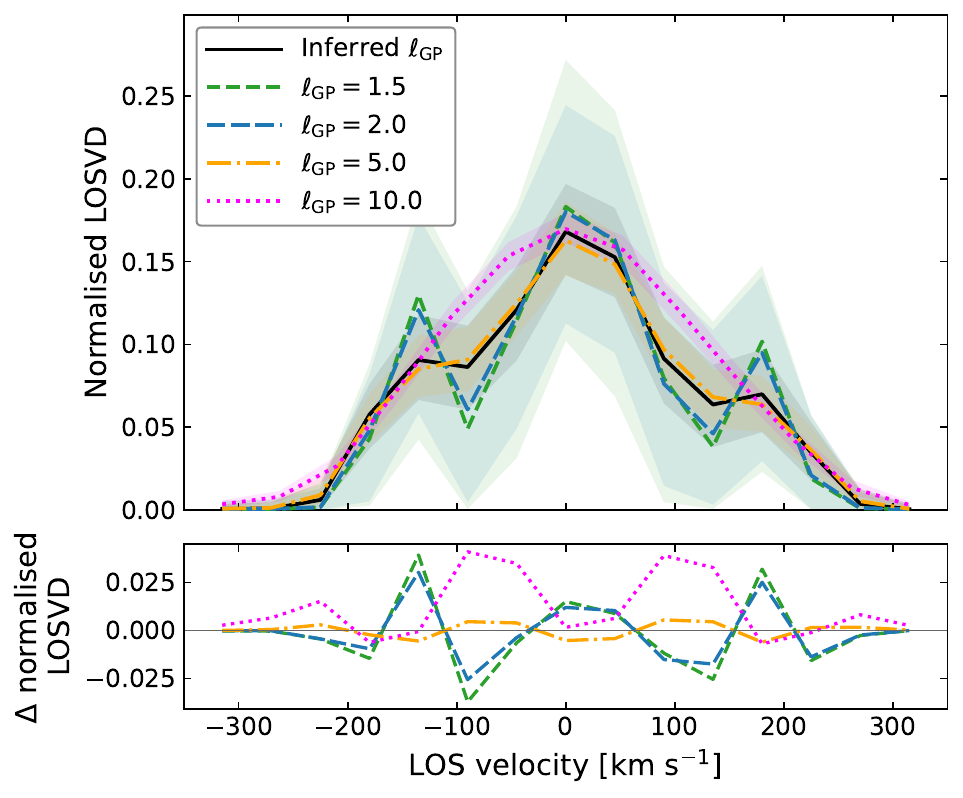}
    \caption{
    Sensitivity of the recovered central MUSE LOSVD to the adopted GP correlation length. Top: Posterior median LOSVDs for the fiducial analysis with inferred $\ell_{\rm GP}$ (black) compared with the four analyses with $\ell_{\rm GP}$ fixed to $1.5$, $2$, $5,$ and $10$ velocity bins. The shaded regions indicate the corresponding 68\% credible intervals. Bottom: Difference between each fixed-$\ell_{\rm GP}$ solution and the fiducial inferred-$\ell_{\rm GP}$ reconstruction. Since all runs share the same velocity sampling, the LOSVDs are shown as probabilities per velocity bin, normalised to $\sum_j l_j=1$.}
    \label{fig:muse_0_all}
\end{figure}

To assess the sensitivity of the recovered LOSVDs to the adopted regularisation, we repeated the inference for the central MUSE spectrum using four fixed values, $\ell_{\rm GP}=1.5$, $2$, $5$ and $10$ velocity bins, corresponding to $67.5$, $90$, $225$ and $450~\mathrm{km\,s^{-1}}$ at the MUSE velocity sampling, while keeping all other model parameters identical to the fiducial analysis. These values span a factor of nearly seven and bracket the inferred correlation length. Because $\ell_{\rm GP}$ is fixed deterministically in these runs, the truncation of the prior does not apply, and the largest value tested lies well outside the support $[1,6]$ assumed when the hyperparameter is inferred; the test therefore probes a range of regularisation strengths that the fiducial inference could not have reached. At the opposite extreme, $\ell_{\rm GP}=1.5$ leaves only immediately adjacent velocity bins correlated, since bins separated by two or more $\Delta v$ already fall outside the compact support of the kernel. The resulting LOSVDs are compared in Fig.~\ref{fig:muse_0_all}. As expected, the GP correlation length primarily affects the amount of small-scale velocity-space structure recovered. Smaller values of $\ell_{\rm GP}$ allow sharper local maxima and minima together with larger posterior uncertainties, whereas progressively larger values produce smoother LOSVDs by correlating neighbouring velocity bins over wider velocity intervals. The inferred-$\ell_{\rm GP}$ solution naturally lies between these two extremes, indicating that the adaptive inference selects an intermediate degree of regularisation without converging to either excessively weak or strong smoothing.

Importantly, the broad LOSVD morphology remains stable over the full range of tested correlation lengths. The residuals shown in the lower panel of Fig.~\ref{fig:muse_0_all} are confined to localised velocity intervals and remain small compared to the overall LOSVD amplitude. Likewise, the integrated kinematics are essentially unaffected: across all tested configurations, the recovered mean velocity varies by only $0.3~\mathrm{km\,s^{-1}}$ and the velocity dispersion by $0.5~\mathrm{km\,s^{-1}}$.

\section{Sensitivity to the velocity bin width}
\label{appendix:velscale}

The adopted velocity bin width, $\Delta v$, determines the numerical sampling of the recovered LOSVD and should therefore be chosen in relation to the instrumental spectral resolution. While sampling substantially more finely than the instrumental LSF does not recover additional independent physical information, excessively coarse sampling may suppress genuine velocity-space structure. Since the velocity grid is a modelling choice rather than a physical parameter, it is important to assess which LOSVD features remain stable when the adopted sampling is varied. We note that $\Delta v$ and $\ell_{\rm GP}$ are not independent: because $\ell_{\rm GP}$ is expressed in velocity bins, changing $\Delta v$ at fixed $\ell_{\rm GP}$ also changes the physical smoothing scale, so the test below probes the combined effect of the two choices.

\begin{figure}[!htbp]
    \centering
    \includegraphics[width=0.9\linewidth]{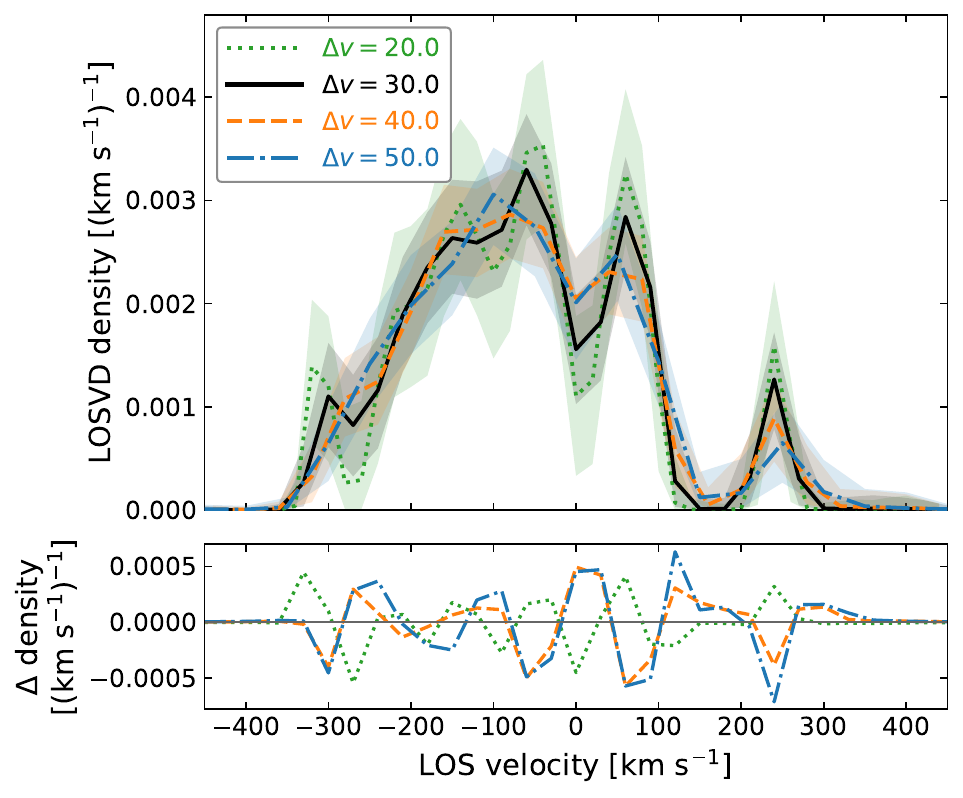}
    \caption{Sensitivity of the recovered central SINFONI LOSVD to the adopted velocity bin width, $\Delta v$. Top: Comparison of posterior median LOSVDs obtained with velocity bin widths of $\Delta v=20$, $30$, $40$, and $50~\mathrm{km\,s^{-1}}$. Shaded regions indicate the corresponding 68\% credible intervals. Bottom: Difference between each alternative sampling and the fiducial $\Delta v=30~\mathrm{km\,s^{-1}}$ reconstruction, evaluated on the fiducial velocity grid.}
    \label{fig:velscale_s}
\end{figure}

To investigate the sensitivity of the inferred LOSVDs to the adopted velocity sampling, we repeated the analysis of the central SINFONI spectrum using velocity bin widths of $\Delta v=20$, $40$, and $50~\mathrm{km\,s^{-1}}$, in addition to the fiducial choice of $\Delta v=30~\mathrm{km\,s^{-1}}$, while keeping all other model parameters fixed. The resulting LOSVDs are compared in Fig.~\ref{fig:velscale_s}.

For a meaningful comparison of different velocity samplings, the LOSVDs are shown as probability densities rather than probabilities per velocity bin. Because wider velocity bins naturally contain more integrated probability, directly comparing the per-bin probabilities would artificially increase the amplitudes of coarser samplings even if the underlying continuous LOSVD were unchanged. Dividing by the velocity bin width removes this numerical effect and allows the inferred LOSVD shapes to be compared directly.

The recovered LOSVD depends primarily on the velocity sampling at the level of its fine-scale structure. The finer $\Delta v=20~\mathrm{km\,s^{-1}}$ sampling produces more pronounced local fluctuations and correspondingly larger uncertainties, indicating that these small-scale features are only weakly constrained by the data. Conversely, the coarser $\Delta v=40$ and $50~\mathrm{km\,s^{-1}}$ reconstructions smooth some of the narrow extrema present in the fiducial $\Delta v=30~\mathrm{km\,s^{-1}}$ LOSVD. The residuals in the lower panel of Fig.~\ref{fig:velscale_s} illustrate these sampling-dependent differences relative to the fiducial reconstruction.

Despite these local differences, the overall LOSVD morphology remains stable across all tested velocity samplings. The broad asymmetric structure and the main velocity-space features are recovered consistently, whereas the precise amplitudes and widths of individual extrema vary with $\Delta v$. The fiducial choice of $\Delta v=30~\mathrm{km\,s^{-1}}$ therefore provides a compromise between resolving velocity-space structure and avoiding poorly constrained fluctuations associated with finer sampling. These tests indicate that the principal conclusions of this work are insensitive to reasonable variations in the adopted velocity discretisation. We performed the same test for MUSE by repeating the fiducial analysis with the coarser samplings $\Delta v=52.5$ and $75~\mathrm{km\,s^{-1}}$. In the central bin, $V$ changes by at most $1~\mathrm{km\,s^{-1}}$ with respect to the fiducial $\Delta v=45~\mathrm{km\,s^{-1}}$, and $\sigma$ changes from $119.5$ to $119.4$ and $116.1~\mathrm{km\,s^{-1}}$, respectively, compared with a $1\sigma$ uncertainty of about $3~\mathrm{km\,s^{-1}}$. As for SINFONI, the broad LOSVD shape is preserved, whereas the narrow features depend on the sampling: the weak secondary maxima near $-140$ and $+175~\mathrm{km\,s^{-1}}$ weaken to shoulders at $\Delta v=52.5~\mathrm{km\,s^{-1}}$ and are no longer visible at $75~\mathrm{km\,s^{-1}}$.

\section{Coherence of LOSVD features}
\label{appendix:coherence}

The complex LOSVDs recovered with \textsc{Bayes-LOSVD} raise the question of whether their non-Gaussian features represent coherent structures across the field or arise independently in individual spatial bins. We use `coherence' here in two distinct senses, which we keep separate throughout. Spatial coherence means that a LOSVD property is organised into an extended structure on the sky, whereas velocity-space recurrence means that a comparable deviation from a smooth profile appears at similar line-of-sight velocities in many bins, irrespective of where those bins lie. We performed two complementary tests that respectively address these two questions and do not give the same answer. Velocity quantile maps probe whether the LOSVD width and asymmetry exhibit spatially coherent patterns on the sky, while standardised residual heatmaps test whether similar velocity-dependent LOSVD structure recurs across many spatial bins.

\subsection{Spatial coherence: Velocity quantile maps}

\begin{figure*}[h!]
    \centering
    \includegraphics[width=0.85\linewidth]{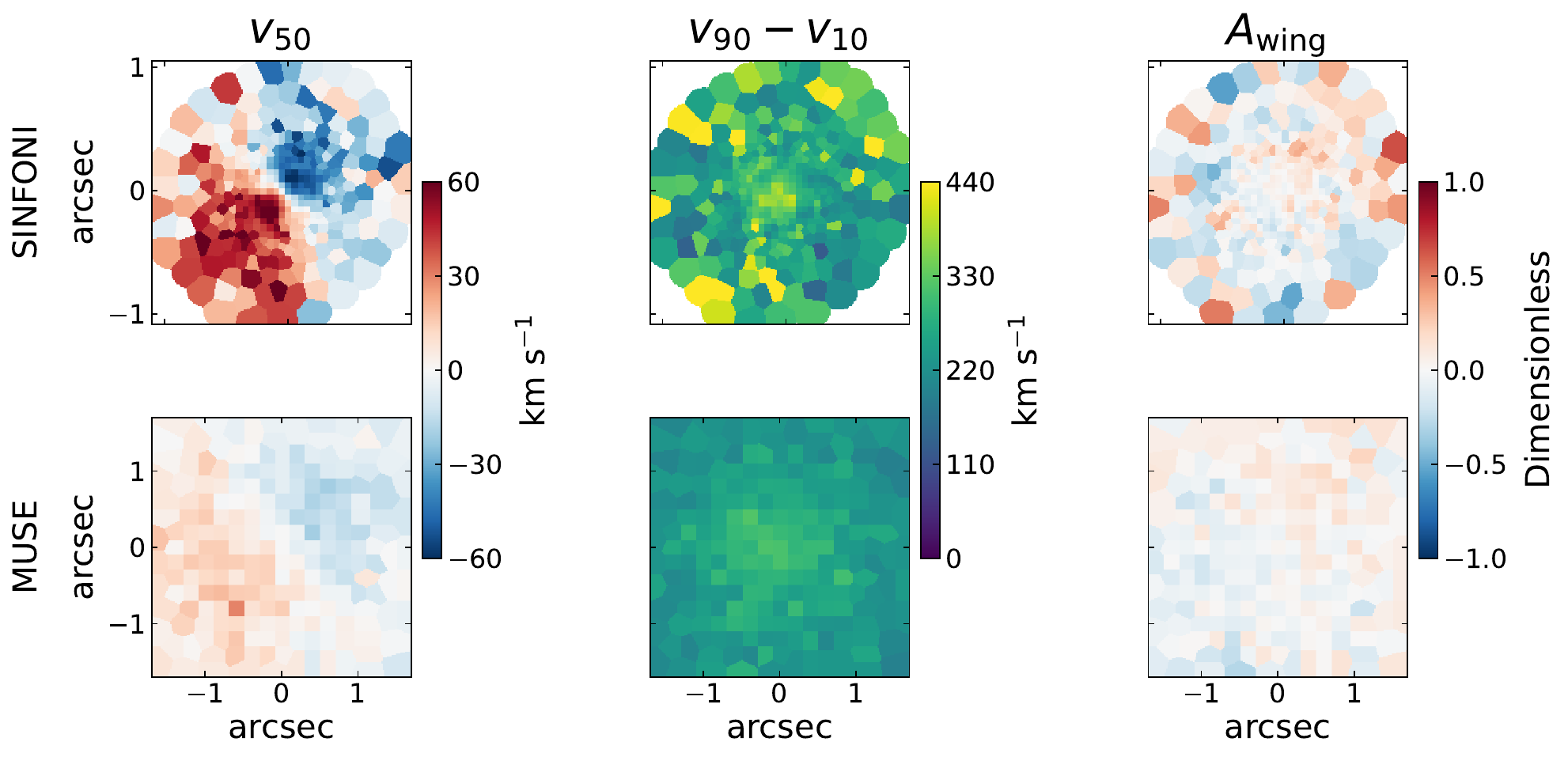}
\caption{Spatial maps of LOSVD quantile diagnostics for SINFONI (top row) and MUSE (bottom row). From left to right, the panels show the median velocity of the LOSVD ($v_{50}$, relative to the systemic velocity), the inter-quantile width ($W_{10-90}=v_{90}-v_{10}$), and the wing-asymmetry parameter $A_{\rm wing}$, all derived from the posterior-median LOSVD of each bin.}
    \label{fig:quantiles}
\end{figure*}

For each \textsc{PowerBin}, the posterior-median LOSVD was treated as a one-dimensional probability distribution in velocity, with the LOSVD amplitude used as the weight. The velocity quantiles were obtained by interpolating the cumulative distribution evaluated at the edges of the velocity bins, i.e. assuming that each bin is uniformly populated, and are given relative to the systemic velocity of each dataset (Sect.~\ref{sec:kinematics}). Rather than considering the velocity quantiles individually, we derived three quantities that isolate different aspects of the LOSVD morphology. Figure~\ref{fig:quantiles} shows maps of the median velocity of the LOSVD, $v_{50}$, the inter-quantile width,
\begin{equation}
    W_{10-90} = v_{90}-v_{10},
\end{equation}
and the wing asymmetry,
\begin{equation}
    A_{\rm wing}
    =
    \frac{(v_{90}-v_{50})-(v_{50}-v_{10})}
         {v_{90}-v_{10}}.
\end{equation}

The median velocity, $v_{50}$, describes the central location of the LOSVD and traces the large-scale velocity field. The inter-quantile width $W_{10-90}$ measures the velocity interval containing the central 80\% of the LOSVD weight and is independent of the absolute location of the LOSVD in velocity space. The parameter $A_{\rm wing}$ compares the velocity extents on either side of the median. A value of $A_{\rm wing}=0$ indicates that $v_{10}$ and $v_{90}$ are equidistant from the median, which does not necessarily imply a symmetric profile, while positive and negative values indicate a more extended positive- and negative-velocity side, respectively.

The $W_{10-90}$ maps of both datasets show a central increase, which corresponds to the central peak in the velocity dispersion (Fig.~\ref{fig:ppxf_bayes}). Beyond this, the SINFONI map exhibits appreciable bin-to-bin variations, in particular in the low-\sn\ outer bins, while the MUSE map is smoother and more homogeneous. The $A_{\rm wing}$ maps contain local positive and negative variations, particularly in the SINFONI data. Their main large-scale pattern is an anti-correlation with the velocity field, which is most apparent in the MUSE map: the LOSVDs extend further towards the systemic velocity, the signature of rotation also seen in $h_3$ (Sect.~\ref{sec:kinematics}), with which $A_{\rm wing}$ is tightly correlated. The stronger small-scale variations in the SINFONI maps may partly reflect its finer spatial sampling, although differences in signal-to-noise ratio, binning, and LOSVD uncertainties may also contribute.

Apart from these signatures of the central dispersion peak and of the rotation, no obvious extended pattern is detected in the displayed width and wing-asymmetry maps, and the width and wing asymmetry otherwise vary predominantly between individual or neighbouring bins. Since both quantities are compressed summaries of the LOSVD, a weak coherent component could nevertheless remain undetected in them. This is a statement about spatial organisation only, and does not preclude the velocity-space recurrence examined next.

\subsection{Velocity-space recurrence: Standardised residual heatmaps}

\begin{figure}[h!]
    \centering
    \includegraphics[width=\linewidth]{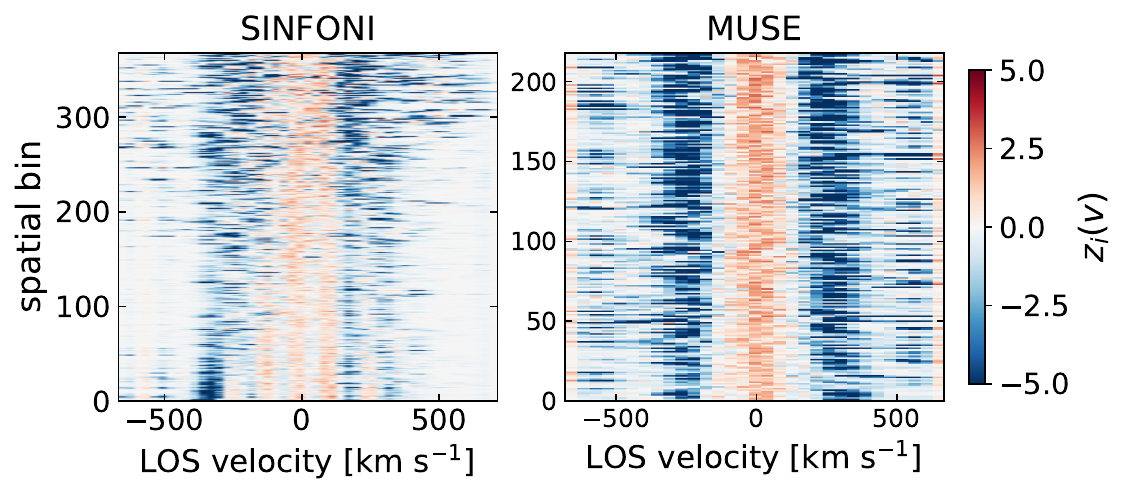}
    \caption{Standardised LOSVD residual heatmaps for SINFONI (left) and MUSE (right). Each row corresponds to one spatial bin, ordered by the native bin numbering; each column represents line-of-sight velocity relative to the systemic velocity. The colour scale shows the standardised residual.}
    \label{fig:heatmap}
\end{figure}

The velocity-quantile maps characterise the spatial distribution of
integrated LOSVD properties, but may be insensitive to low-amplitude
features that recur at similar velocities across many spatial bins.
We therefore tested for recurring structure in velocity space by comparing
each posterior-median LOSVD with a Gaussian-smoothed version of the
same profile,

\begin{equation}
z_i(v)=
\frac{L_i(v)-S_i(v)}
{\sigma_{\rm post,i}(v)},
\end{equation}

\noindent where $L_i(v)$ is the posterior-median LOSVD in spatial bin $i$,
$S_i(v)$ is a Gaussian-smoothed reference LOSVD, and
\begin{equation}
\sigma_{\rm post,i}(v)
=
\frac{L_{84,i}(v)-L_{16,i}(v)}{2}
\end{equation}
is the posterior uncertainty in the LOSVD amplitude at velocity $v$,
estimated from the 16th--84th percentile credible interval. Here, $L_{16,i}(v)$ and $L_{84,i}(v)$ denote the 16th and 84th percentiles of the posterior LOSVD distribution, respectively.
The resulting heatmaps are shown in Fig.~\ref{fig:heatmap}. Residuals that recur at similar velocities in many bins appear as vertical bands, whereas deviations confined to individual bins produce a more irregular pattern.

The MUSE heatmap displays a pronounced and repeated residual structure across most bins. A positive residual near the systemic velocity is flanked by negative residuals at intermediate positive and negative velocities. This pattern is largely expected by construction: subtracting a smoothed version of any single-peaked profile leaves a positive residual at the peak and negative residuals on its flanks. It therefore mainly shows that the MUSE LOSVDs share a broadly similar, peaked shape, rather than indicating additional substructure.

The SINFONI heatmap shows a related but more structured pattern.
In particular, several distinct residual peaks are visible among the
central, high-\sn bins, suggesting that recurring velocity-space
substructure is present close to the nucleus. At the same time, the
amplitude and velocity location of these features vary more strongly
from bin to bin than in MUSE. This is consistent with the higher
spatial resolution of SINFONI, which preserves a greater diversity of
local LOSVD shapes, whereas the broader MUSE PSF produces stronger
spatial averaging.

The heatmaps therefore demonstrate that similar velocity-dependent deviations
recur across many bins, but they do not uniquely identify their physical origin
or establish that each residual peak corresponds to a distinct dynamical
component. One possible contribution is unaccounted-for sky residuals: since they occur at a fixed observed wavelength, they would appear as spatially uniform features at a fixed line-of-sight velocity in many bins. Nevertheless, the repeated structure among the central SINFONI bins
indicates that at least part of the detailed LOSVD morphology recurs in velocity
space rather than being confined to isolated individual bins. This recurrence and
the absence of spatial organisation found from the velocity-quantile maps above
are not in conflict: the finer features appear at reproducible line-of-sight
velocities across many bins without tracing a contiguous structure that could be
delineated on the sky. The implications of this distinction for the physical
interpretation of the recovered LOSVDs are discussed in
Sect.~\ref{sec:physinterp}.

\end{appendix}

\end{document}